\documentclass[pdflatex,sn-mathphys-num]{sn-jnl}

\usepackage[T1]{fontenc}
\usepackage{graphicx}%
\usepackage{multirow}%
\usepackage{amsmath,amssymb,amsfonts}%
\usepackage{amsthm}%
\usepackage{mathrsfs}%
\usepackage[title]{appendix}%
\usepackage{xcolor}%
\usepackage{textcomp}%
\usepackage{manyfoot}%
\usepackage{booktabs}%
\usepackage{algorithm}%
\usepackage{algorithmicx}%
\usepackage{algpseudocode}%
\usepackage{listings}%
\usepackage{xr}
\usepackage[normalem]{ulem}
\usepackage{tikz}
\usepackage{comment}
\usetikzlibrary{calc}
\DeclareMathOperator{\Var}{Var}

\theoremstyle{thmstyleone}%
\theoremstyle{thmstyletwo}%

\theoremstyle{thmstylethree}%

\begin{document}

\title[Article Title]{Josephson dynamics in a continuously driven polariton molecule revealed by multiport homodyne detection}


\author*[1]{\fnm{Elena} \sur{Rozas}}\email{elena.rozas@tu-dortmund.de} \equalcont{These authors contributed equally to this work.}

\author[2]{\fnm{Enrico} \sur{Greppi}} \equalcont{These authors contributed equally to this work.}

\author[1]{\fnm{Juliane} \sur{Rütter}}

\author[3]{\fnm{Siddhartha} \sur{Dam}}

\author[3]{\fnm{Simon} \sur{Betzold}}

\author[3]{\fnm{Sven} \sur{Höfling}}

\author[2]{\fnm{Guillaume} \sur{Malpuech}}\email{guillaume.malpuech@uca.fr}

\author[2,4]{\fnm{Dmitry} \sur{Solnyshkov}}

\author[1,5]{\fnm{Marc} \sur{A{\ss}mann}}

\affil*[1]{Department of Physics, TU Dortmund University, 44227 Dortmund, Germany}

\affil[2]{\orgdiv{Institut Pascal, PHOTON-N2},
\orgname{Université Clermont Auvergne, CNRS, Clermont INP},
\orgaddress{\city{Clermont-Ferrand}, \postcode{63000}, \country{France}}}

\affil[3]{Julius-Maximilians-Universität Würzburg, Physikalisches Institut and Würzburg-Dresden Cluster of Excellence ctd.qmat, Lehrstuhl für Technische Physik, Am Hubland, 97074 Würzburg, Germany.}

\affil[4]{Institut Universitaire de France (IUF), 75231 Paris, France}

\affil[5]{Center for Advanced Exploration of Dynamics Across Limits Using Spectroscopy (DAEDALUS), TU Dortmund University, 44227 Dortmund, Germany}

\abstract{The coherent dynamics of macroscopic quantum states have long been explored in superfluid helium and Bose–Einstein condensates. When coupled through a tunnel barrier, these systems can exhibit nonlinear Josephson physics. Exciton-polariton condensates extend this phenomenology to driven-dissipative systems, where Josephson oscillations have so far only been observed as a transient response following pulsed excitation. Whether such oscillations can instead persist under stationary continuous-wave ($cw$) excitation, remains largely unexplored. Here, we investigate a polariton molecule formed by two coupled micropillars under cw excitation using multiport homodyne detection to access their phase and amplitude statistics. By introducing a relative time delay between the detected fields with picosecond resolution, we reveal spontaneous dynamical correlations that are concealed in time-averaged observables. When out of equilibrium, condensation occurs  in both energetically split bound and anti-bound states of the molecules. Correlation measurements show spatio-temporal Josephson oscillations of both amplitude and phase, demonstrating that the two mode condensates are in a coherent superposition. 
These oscillations vanish when condensation occurs in the ground state only. The decrease of correlations versus delay measures the condensate's coherence time. Our homodyne technique reveals hidden coherent dynamics and opens new possibilities for probing a wide range of non equilibrium driven-dissipative systems.
}

\keywords{Exciton-polaritons, Photonic molecules, Josephson oscillations, dynamical correlations}



\maketitle

Ultrafast dynamics characterize many fundamental processes in semiconductor and photonic systems, from carrier relaxation and exciton formation to coherent many-body and collective phenomena \cite{rossi2002theory}. 
These processes often evolve on picosecond or sub-picosecond timescales, rendering their direct temporal resolution challenging. Such dynamics are conventionally accessed by time-resolved spectroscopy, in which pulsed excitation or an external perturbation triggers a transient response of the system \cite{abbarchi2013macroscopic,zong2023emerging}. However, semiconductor and photonic systems can also exhibit multimode emission under continuous wave ($cw$) excitation ~\cite{Christopoulos2007,Galbiati2012,Wright2017,souissi2024mode}. In this excitation regime, standard spectroscopy techniques cannot distinguish between a statistical mixture or a quantum superposition state where coherent temporal oscillations such as Josephson oscillations ~\cite{Coates1994} or space time solitons ~\cite{grelu2012dissipative} would be present but obscured.

In this regime, these dynamics are indeed concealed, since they are too fast for real-time tracking, time-averaged observables do not reveal them, while the absence of a well-defined temporal trigger prevents conventional time-resolved measurements \cite{wen2026temporally}. Homodyne detection \cite{smithey1993measurement, lvovsky2009continuous} offers a route to overcome this limitation \cite{luders2023continuous} by accessing the statistical properties of the emitted optical field on a sub-picosecond timescale \cite{McAlister1997, Roumpos2013, assmann2010measuring}. By resolving the field quadratures, one gains simultaneous access to amplitude and phase statistics that may encode the underlying dynamics, if present~\cite{luders2023tracking}. In addition, correlation measurements provide access to collective many-body properties of the emitted field that are inaccessible through intensity measurements alone \cite{glauber1963quantum}. Introducing time-delayed correlation measurements enables one to gain additional information on the coherence and temporal dynamics of a system~\cite{wiersig2009direct,assmann2010measuring,assmann2009higher, sparapassi2022transient}.
We extend these concepts into a general approach for probing ultrafast coherent dynamics.

Cavity exciton-polaritons \cite{kavokin2017microcavities} provide an ideal testbed for this approach~\cite{luders2021quantifying}. Their hybrid light–matter character combines strong nonlinear interactions with direct access to their optical field. Their bosonic nature enables Bose-Einstein condensation \cite{kasprzak2006bose}, which, owing to their short lifetime, is driven-dissipative and occurs out of equilibrium, with multimode emission under non-resonant cw pumping \cite{Christopoulos2007,wertz2010spontaneous,Galbiati2012,bloch2022non}.
One specific geometry where multimode condensation occurs is that of artificial molecules or lattices, where coupled pillars realize atomic-like states for polaritons \cite{jacqmin2014direct}. When just two pillars are coupled, this implements a bosonic Josephson junction \cite{smerzi1997quantum,raghavan1999coherent}, a well-established setting for polariton physics in both theory \cite{shelykh2008josephson,gavrilov2014nonlinear,flayac2017nonclassical,lebedev2017exciton,voronova2025exciton,kavokin2022polariton} and experiment \cite{lagoudakis2010coherent,Galbiati2012,abbarchi2013macroscopic,tanese2013polariton,ohadi2016nontrivial,adiyatullin2017periodic}. In a basic picture, the two coupled atomic-like states form a bound and anti-bound state split in energy by the tunneling strength. Their coherent superposition creates Josephson-like oscillations, which manifest as a periodic transfer of particles from one pillar to the other. When pulsed excitation provides a time reference, these picosecond oscillations, and their suppression by non-linear self-trapping can be followed directly with time-resolved detection \cite{abbarchi2013macroscopic}.

Under cw pumping, however, no such reference exists. Although coherence times of a single condensate can be quite long~\cite{fontaine2022kardar}, thermalization can also be very efficient~\cite{wertz2009spontaneous,Snoke2024}. It is therefore not obvious whether multi-mode emission from the junction reflects a true quantum superposition, and hence Josephson dynamics, or a classical mixture of states~\cite{luders2021quantifying}. Even when coherent exchange between the condensates is present, the resulting oscillations may be hidden in time-averaged emission~\cite{Galbiati2012,ohadi2016nontrivial}. In such a continuously-driven stationary regime, the Josephson dynamics may nevertheless remain encoded in the field statistics of the two condensates.

In this work, we use multiport homodyne detection to reveal Josephson dynamics in a continuously non-resonantly driven polariton molecule. We simultaneously reconstruct the phase-space statistical distribution of two coupled condensates at an unprecedented resolution. Then, we introduce a controlled relative time delay between their emitted fields, allowing their amplitude and relative phase correlations to be resolved in time without perturbing the stationary state. These quantities reveal periodic oscillations whose frequency follows the energy separation between the eigenstates, 
identifying the underlying dynamics as coherent Josephson oscillations. By optically tuning this energy separation, we further control the periodicity and suppress the oscillatory regime. Our results establish delay-dependent field correlations as a route to accessing a wide range of ultrafast dynamics of sustained oscillations, inaccessible in stationary measurements.

\subsection*{Driven-dissipative polariton molecule}

\begin{figure*}[h]
\centering
\includegraphics[width=1.0\textwidth]{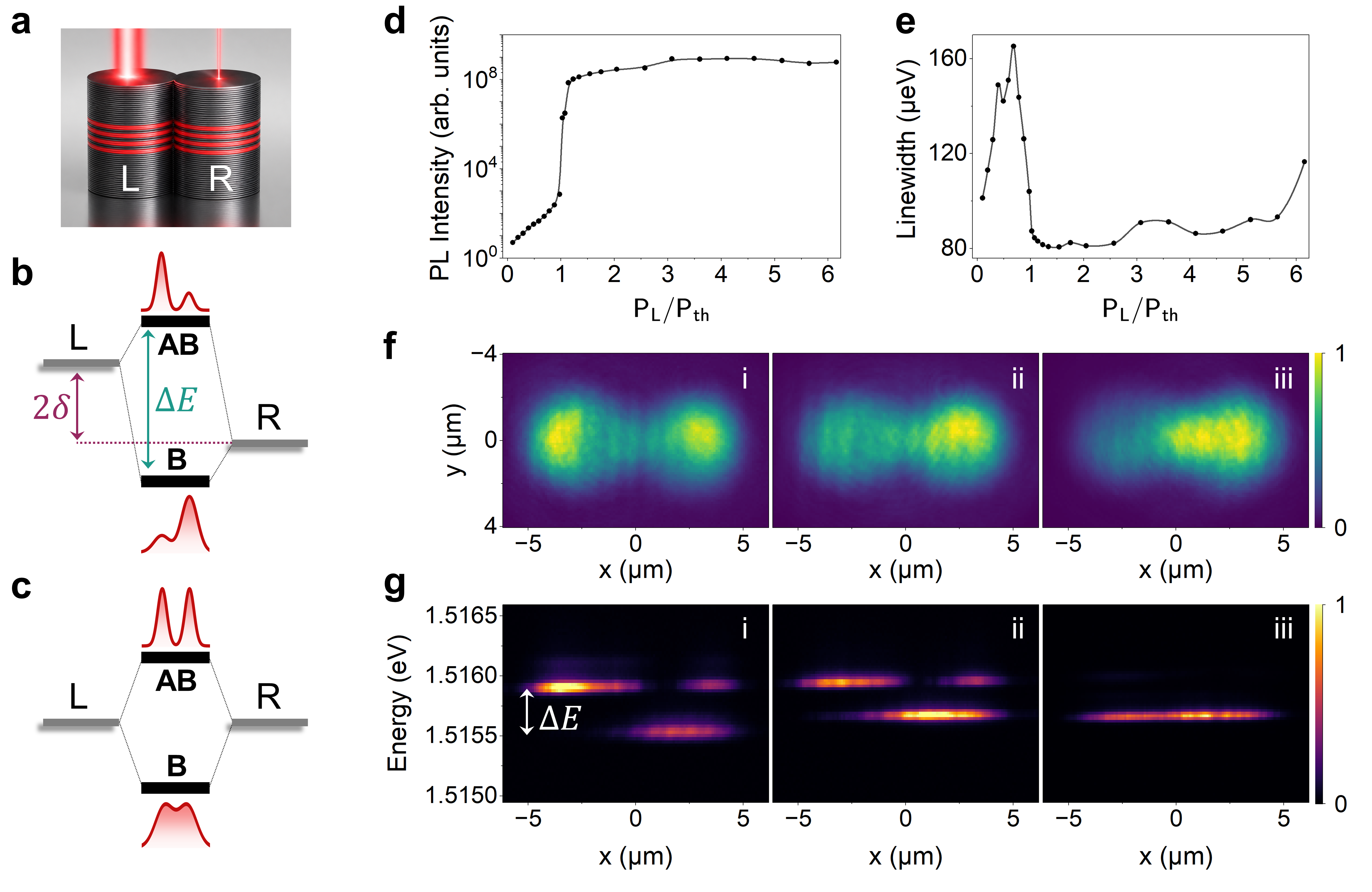}
\caption{\textbf{Characterization and optical control of the polariton dimer.}
 \textbf{a} Schematic representation of a two coupled left (L) and right(R) micropillar system. \textbf{b} Energy diagram for detuned pillars. The coupling between the ground states of the two micropillars produces lower-energy bonding (B) and higher-energy antibonding (AB) modes, separated by $\Delta E = 2 \sqrt{\delta^2+J^2}$, where $2\delta$ is the energy detuning between the L and R pillars and $J$ is the tunneling coefficient. The red profiles illustrate the spatial intensity distributions. \textbf{c} At zero detuning ($\delta = 0$), both the B and AB modes correspond to symmetric intensity distributions.
 \textbf{d} Integrated photoluminescence (PL) intensity with increasing pump power applied exclusively to the L micropillar ($P_{\mathrm{L}}$), normalized to the condensation threshold $(P_{\mathrm{th}})$. \textbf{e} Corresponding PL linewidth. \textbf{f} Real-space images of the dimer at fixed $P_{\mathrm{L}}=4\,P_{\mathrm{th}}$ and increasing right-site pump power: $P_{\mathrm{R}}=0$ (i), $0.4\,P_{\mathrm{th}}$ (ii), and $1.3\,P_{\mathrm{th}}$ (iii). \textbf{g} Spatially-resolved spectra corresponding to the same conditions shown in \textbf{f}. In (i) and (ii), condensation takes place in both the bonding and antibonding states of the molecule. In (iii) condensation takes place only in the bonding (ground) state.}\label{fig1}

\end{figure*}

To investigate the intrinsic dynamics of the polariton molecule, we first characterize the coupled system and identify the excitation regime in which the polariton condensates form a stable stationary state. The polariton molecule consists of two coupled 6~$\mu$m micropillars, each supporting 0D confined exciton-polariton modes, as illustrated in Fig. \ref{fig1}a. The spatial overlap between the left (L) and right (R) pillars gives rise to an effective coupling strength that allows tunneling between the two sites. The energy difference between the s- and p-like states of each pillar is sufficiently larger than the tunneling energy, so p-like states can be neglected. We excite the polariton molecule nonresonantly with a cw laser focused onto the left micropillar. The excitation spot has a diameter of 4~$\mu$m, sufficiently smaller than the pillar diameter to ensure that the pump remains confined to the left site. This specific pumping scheme creates an exciton reservoir in the left pillar. Repulsive interactions between excitons and exciton-polaritons shift the local polariton energy, thereby inducing an energy detuning of $2\delta$ between the pillars. Further details of the sample and experimental configuration are provided in Methods. 

The energy structure of the coupled system is illustrated in Fig. \ref{fig1}b and c. It can be found by using a tight-binding Hamiltonian (neglecting  interactions in the condensate):
\begin{equation}
H = \left( {\begin{array}{*{20}{c}}
  \delta &{ - J} \\ 
  { - J}& -\delta 
\end{array}} \right).
\end{equation}
whose diagonalization yields lower-energy bonding (B) and higher-energy antibonding (AB) modes, separated by $\Delta E = 2 \sqrt{\delta^2+J^2}$, where $2\delta$ is the energy detuning between the two sites and $J$ is the tunneling coefficient. For finite detuning, the eigenstates become spatially asymmetric, with their relative polariton occupation in the two pillars determined by the ratio between detuning and coupling. Accordingly, the bonding state is predominantly localized in the right pillar and the antibonding state in the left pillar. The exciton reservoir therefore overlaps more strongly with the higher energy (anti-bound) state, which is favored from this point of view, whereas energy relaxation favors condensation in the bound state, suggesting that mode competition could occur.

We first characterize the condensation regime under excitation of the left micropillar alone. Fig.~\ref{fig1}d shows the integrated photoluminescence from the L site as a function of pump power applied exclusively to that site ($P_{\mathrm{L}}$). Above the condensation threshold $(P_{\mathrm{th}})$, the emission reaches a plateau-like regime. We therefore set $P_{\mathrm{L}}=4\,P_{\mathrm{th}}$ for the subsequent measurements, ensuring operation away from the strong intensity fluctuations occurring near threshold~\cite{rozas2026temporal}. This choice is further supported by the linewidth narrowing shown in Fig. \ref{fig1}e, which decreases from 165~$\mu\mathrm{eV}$ to 86~$\mu\mathrm{eV}$ at 4~$P_{\mathrm{th}}$, consistent with condensate formation.

The relative energies and occupations of the bonding and antibonding modes can be controlled by introducing a second, weaker, non-resonant pump on the right site $(P_{\mathrm{R}})$ while maintaining the asymmetric excitation conditions across the dimer. The corresponding real-space emission and the spatially resolved spectra for three representative values of $(P_{\mathrm{R}})$ are depicted in Fig. \ref{fig1}f and g, respectively. At $P_{\mathrm{R}}=0$, panels (i), the coupled micropillar system exhibits multimode emission supporting both bonding and antibonding states with an energy splitting of $\Delta E=370\,\mu\mathrm{eV}$. Although L and R pillars display similar occupation in real-space, the emission is dominated by the antibonding mode, which shows larger occupation in the left pillar due to reservoir-induced energy detuning. Its antibonding character is reflected in the intensity minimum near the pillar intersection, visible in Fig. \ref{fig1}g(i). By increasing the right-site pump to $P_{\mathrm{R}}=0.4\,P_{\mathrm{th}}$, panels (ii), the energy splitting is reduced to $280\,\mu\mathrm{eV}$ and both bonding and antibonding states show comparable occupation. Finally, at $P_{\mathrm{R}}=1.3\,P_{\mathrm{th}}$, panels (iii), the system enters a single-mode regime ($\mathcal{S}$), in which condensation occurs in the bonding (ground) state alone. The bonding character of the state is well visible in the spatial emission in Fig.~\ref{fig1}f(iii), although it remains slightly asymmetric because of the smaller on-site potential on the R pillar ($\delta \neq 0$). The bonding mode shifts slightly toward lower energy compared to (ii), while the energy splitting increases to $\Delta E=330\,\mu\mathrm{eV}$, with a weak antibonding state still discernible in log scale. This suggests that the effective tunneling between sites is slightly increased due to the presence of the reservoir potential. These observations, including the renormalization of $J$, are consistent with those previously reported in~\cite{Galbiati2012}. A fundamental open question is whether the condensate is in a superposition of the bonding and antibonding states or whether we observe a mixed state formed by stochastic switching between both modes or just a thermal state.

To connect the experimentally identified regimes with the underlying condensate dynamics, we theoretically describe the polariton molecule in a tight-binding approximation using a stochastic Gross–Pitaevskii equation coupled to exciton-reservoir dynamics~\cite{lagoudakis2010coherent} (see Methods). These simulations include stochastic fluctuations of the pump. To enable a quantitative comparison with the experiment, the simulated measurement process accounts for finite photon detection efficiency and the quantum noise of the coherent states.

\subsection*{Intrinsic dynamics of the polariton molecule}

Conventional PL measurements provide access to the spectral and spatial properties of the condensate emission, but cannot reconstruct its full phase-space statistics. Simultaneous access to the amplitude and phase statistics therefore requires quantum optical spectroscopy of the emitted field quadratures \cite{luders2021quantifying, luders2023continuous}. For this purpose, we employ a 16-port homodyne detection scheme that enables the simultaneous reconstruction of the optical states emitted by both micropillars and their correlations. Our homodyne measurements provide the orthogonal field quadratures $\left( \mathrm{q,p} \right)$ of each pillar as a function of a controlled relative delay $\tau$; further details are given in Methods.

\begin{figure}[h]
\centering
\includegraphics[width=0.6\textwidth]{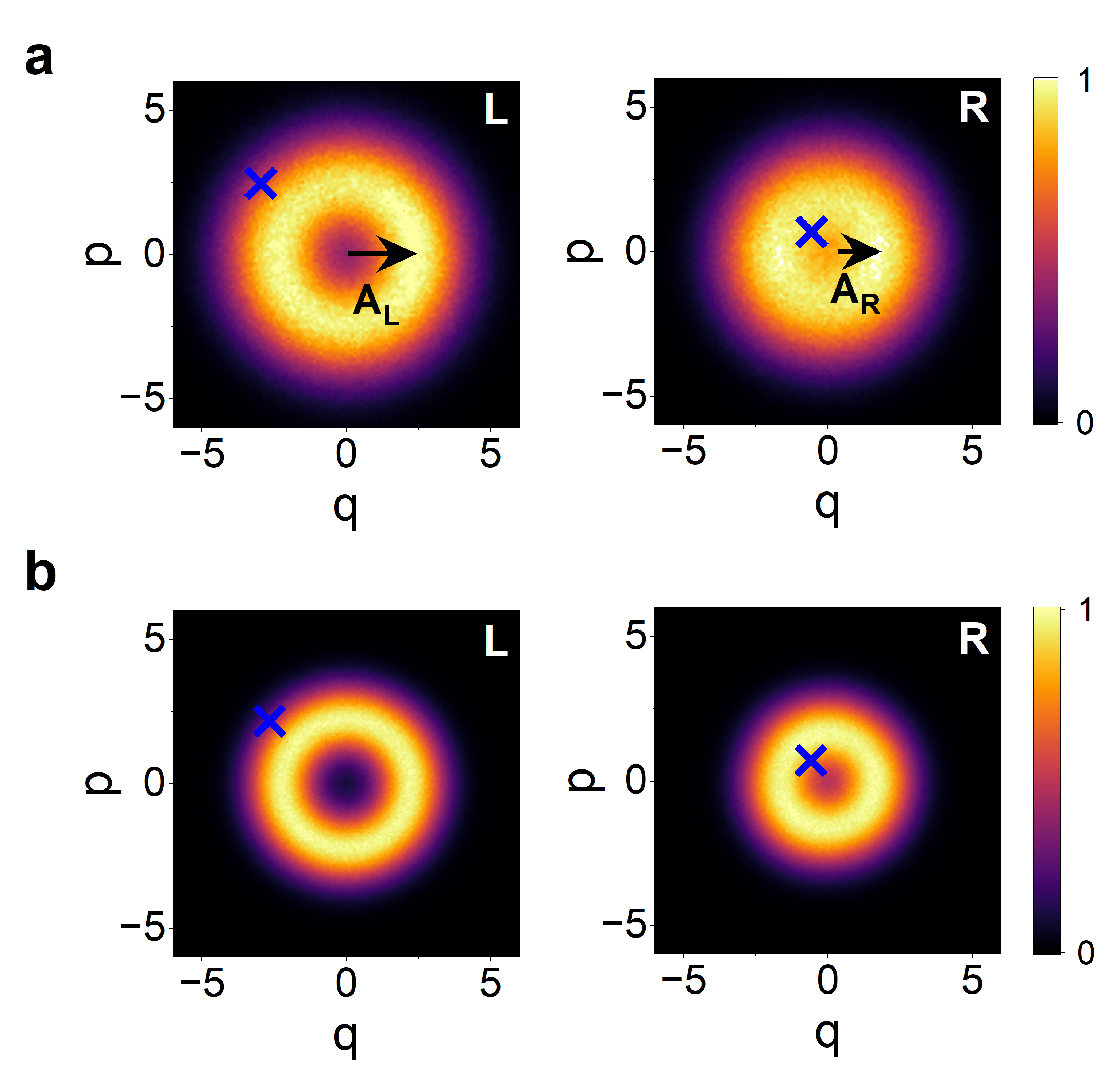}
\caption{\textbf{Two-mode Husimi distributions for the energetically detuned case $\Delta E =370\,\mu eV$.} \textbf{a} Experimentally reconstructed Husimi-Q functions of the left (L) and right (R) condensates. The radial coordinates $\mathrm{A_{L,R}}$ denote the field amplitudes extracted from the corresponding distributions. \textbf{b} Numerically simulated Husimi-Q functions for the same off-resonant configuration as in \textbf{a}, obtained through Eqs. \eqref{TBGPRDM}. The blue crosses mark a single simultaneous measurement in L and R micropillars.}\label{fig2}
\end{figure}

Figure \ref{fig2}a shows the individual reconstructed Husimi-Q functions for both pillars at $\tau=0$ under the multimode emission configuration shown in Fig.~\ref{fig1}a. The blue crosses represent a single joint measurement, whereas the full phase-space distribution is based on the acquisition of 7 million data points, ensuring sufficient statistics. Both distributions exhibit a ring-shaped distribution centered around the origin. The rotational symmetry is a consequence of phase averaging; although the condensates possess a finite field amplitude $A_{L,R}$, their absolute optical phase is not fixed over the acquisition time. 
The larger radial distribution of the left condensate Husimi function indicates a higher field amplitude and coherent occupation, consistent with the asymmetric excitation on the left micropillar only. The corresponding numerically computed individual Husimi functions are shown in Fig.~\ref{fig2}b and reproduce the main features of the experimental distributions. They are obtained by mapping each point of the numerical solution $\Psi$ to $(q_j,p_j)$ in the quadrature space, after accounting for quantum noise (see Methods). 
This discrete set of points is statistically equivalent to the experimentally measured dataset (Supplementary Note 1). 

The presented individual Husimi functions provide information about the statistical properties of each condensate but not about their underlying dynamics, which can be revealed by the Pearson correlation coefficient between the jointly measured amplitudes of the two condensates,
\begin{equation}\label{rho}
\rho(A_L(\tau),A_R)
=
\frac{
\bigg\langle
\bigg(A_L(t+\tau)-\big \langle A_L(t+\tau) \big \rangle\bigg)
\bigg(A_R(t)-\big \langle A_R(t)\big\rangle\bigg)
\bigg\rangle
}
{\sigma_L\sigma_R},
\end{equation}
where $\langle \rangle$ means averaging over $t$. In the following, we denote this quantity by $\rho(\tau)$.

\begin{figure*}[h]
\centering
\includegraphics[width=1.1\textwidth]{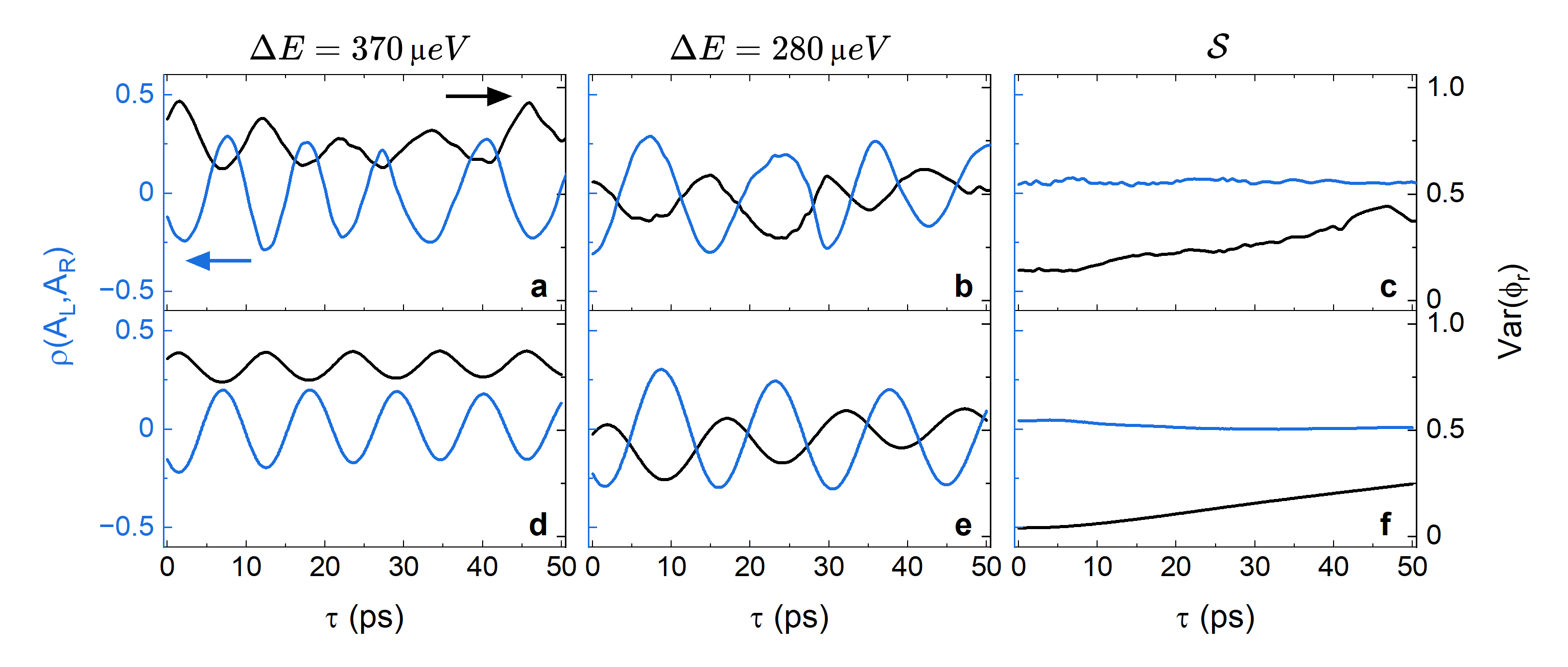}
\caption{\textbf{Amplitude correlation and relative phase localization from multimode to monomode regime.} \textbf{a-c} Experimental Pearson correlation coefficient $\rho \left( \mathrm{A_{L}(\tau),A_{R}}\right)$ between the condensate amplitudes (blue) and  circular variance $\Var \left( \phi_{r}(\tau) \right)$ (black), plotted as functions of the time delay $(\tau)$ for $\Delta E =370,\, 280$ $\,\mu \mathrm{eV}$ and $\mathcal{S}$. \textbf{d-f} Corresponding theoretical results for the same detunings as in a-c. }\label{fig3}
\end{figure*}

The experimentally extracted $\rho(\tau)$ is shown in blue in Fig.~\ref{fig3}(a,b,c) for the three different pumping conditions corresponding to Fig.~\ref{fig1}. We observe pronounced oscillations in~\ref{fig3}(a,b) with a contrast of about 0.5 and periods of 11 and 14.5 ps corresponding perfectly to the energy splitting values between bound and anti-bound states in both cases (370 and 280~$\mu$eV respectively). On the other hand, no oscillations are present when the condensate occupies only the ground state, as expected.
In the following, we explain the mechanism behind the oscillations of $\rho(\tau)$ (see  Methods for details).

If the amplitudes $A_{L,R}$ were not oscillating, $\rho(\tau)$ would be constant. Since $\rho(\tau)$ exhibits oscillations in experiment, the amplitudes $A_{L,R}$ must oscillate as well. We therefore keep the leading terms of their Fourier series:
\begin{equation} \label{twomodemain}
\begin{split}
  &A_R(t)\simeq A_{0,R}+a_{1,R}\cos(\omega_0t)+\eta_R(t) \\
   &A_L(t)\simeq A_{0,L}-a_{1,L}\cos(\omega_0t)+\eta_L(t) \\
  &\omega_0=\frac{\Delta E}{\hbar}; 
  \end{split}  
\end{equation}
where $A_{0,L}$, $A_{0,R}$ are the mean amplitudes corresponding to the radii of the ring-shaped Husimi function shown in Fig.~\ref{fig2}. $\eta_{L,R}(t)$ are randomly fluctuating functions. Several noise sources contribute to $\eta_{L,R}(t)$ (see Methods and Supplementary Information), but the dominant contribution is well approximated by a Gaussian distribution, $\eta_{L,R} \sim \mathcal N_{L,R}(0, \sigma_{L,R}^2)$. The width of the Husimi distribution is given by $2\sqrt{a_{1,L,R}^2+\sigma_{L,R}^2}$.
 
From Eqs.~\eqref{rho},\eqref{twomodemain} the correlation reads (see Methods for details):
\begin{equation}
    \rho(\tau)=-\frac{a_{1,L}a_{1,R}}
    {\sqrt{\left(a_{1,L}^2+2\sigma_L^2\right)\left(a_{1,R}^2+2\sigma_R^2\right)}}
    \cos(\omega_0\tau)
\end{equation}

If coherent oscillations are absent, $a_{1,L,R}=0$ and $\rho(\tau)=0$. In the absence of any noise, $\rho(\tau)=-\cos(\omega_0 \tau)$ (impossible to achieve, since at least quantum fluctuations are always present). In general, the amplitudes of the oscillations in the measured correlations are determined by the ratio of the coherent Josephson oscillation amplitude to the noise. 
The correlation coefficient $\rho(\tau)$ computed numerically from the full model, Eq.~\eqref{TBGPRDM} in Methods, is shown in Fig.~\ref{fig3}(d--f) and agrees well with the experimental data.

The relative phase $\phi_r=\phi_{\mathrm{R}}-\phi_{\mathrm{L}}$ between the condensates provides an independent consistency check. It is the conjugate variable to the population imbalance in Josephson dynamics and is also expected to oscillate, but in quadrature with the amplitude, i.e. as $\sin(\omega_0t)$ for small oscillations. Pearson correlations cannot be applied directly here, because the phase is defined only modulo 2$\pi$, and the measurement introduces an unknown $\tau$-dependent phase shift (see Methods). We therefore use the circular variance, which respects the periodicity of the phase and is insensitive to a constant offset at each delay:
\begin{equation}
\Var \left( \phi_{r}(\tau) \right)= 1-\left|\left\langle e^{i(\phi_{\mathrm{R}}(t)-\phi_{\mathrm{L}}(t+\tau))}\right\rangle\right|, 
\label{eq:CircVar}
\end{equation}

The circular variance ranges from 0 for a perfectly localized phase distribution to 1 for a uniformly scattered phase. Since $\Var \left( \phi_{r} \right)$ does not depend on the position of the distribution relative to the $2\pi$ boundary, it provides an intuitive and robust measure of phase coherence, even for noisy or irregular phase distributions, without requiring phase unwrapping. We provide a detailed analysis of the behavior of $\Var \left( \phi_{r}(\tau) \right)$ for different situations in Supplementary Note 2. In particular, in the simple case of perfect Josephson oscillations at zero detuning without interactions, $\phi_r$ shows a rectangular shape oscillating regularly from $\pi/2$ to $-\pi/2$.
The circular variance shows a triangular profile oscillating in antiphase with the Pearson correlation function and in quadrature with respect to the oscillation of the phase itself. For nonzero detuning, the rectangular and triangular waveforms become  sinusoidal.

Fig.~\ref{fig3}(a,b) show the experimentally extracted circular variance of the phase as a black line whereas the corresponding simulations including noise are shown in Fig.\ref{fig3}(d,e). Theory and experiment are in excellent agreement. Oscillations of $\Var(\phi_r(\tau))$ are in antiphase with respect to the Pearson coefficient $\rho(\tau)$ oscillations.
Such a link between the phase and amplitude dynamical correlations reflects the amplitude--phase coupling characteristic of coherent Josephson dynamics. One can also observe that the variance is closer to 1 when $\Delta E$ is larger, which corresponds to a wider interval covered by the relative phase $\phi_r$.
The single-mode regime is shown in Fig.\ref{fig3}(c,f) and exhibits a completely different behavior without any clear oscillations. The circular variance is close to 0 at $\tau=0$, which indicates a high phase coherence between the left and right pillar. These observations are consistent with well-established results~\cite{abbarchi2013macroscopic,raghavan1999coherent}: as the detuning decreases, the relative phase switches from a running to an oscillating regime, and it becomes locked to a fixed value when a single mode is populated, namely $\phi_r(t)=0$ for the bonding state. In the $S-$configuration, the circular variance then monotonically increases because of the phase fluctuations induced by noise, with a dephasing time of the order of 200~ps.

\begin{figure}[h]
\centering
\includegraphics[width=0.5\textwidth]{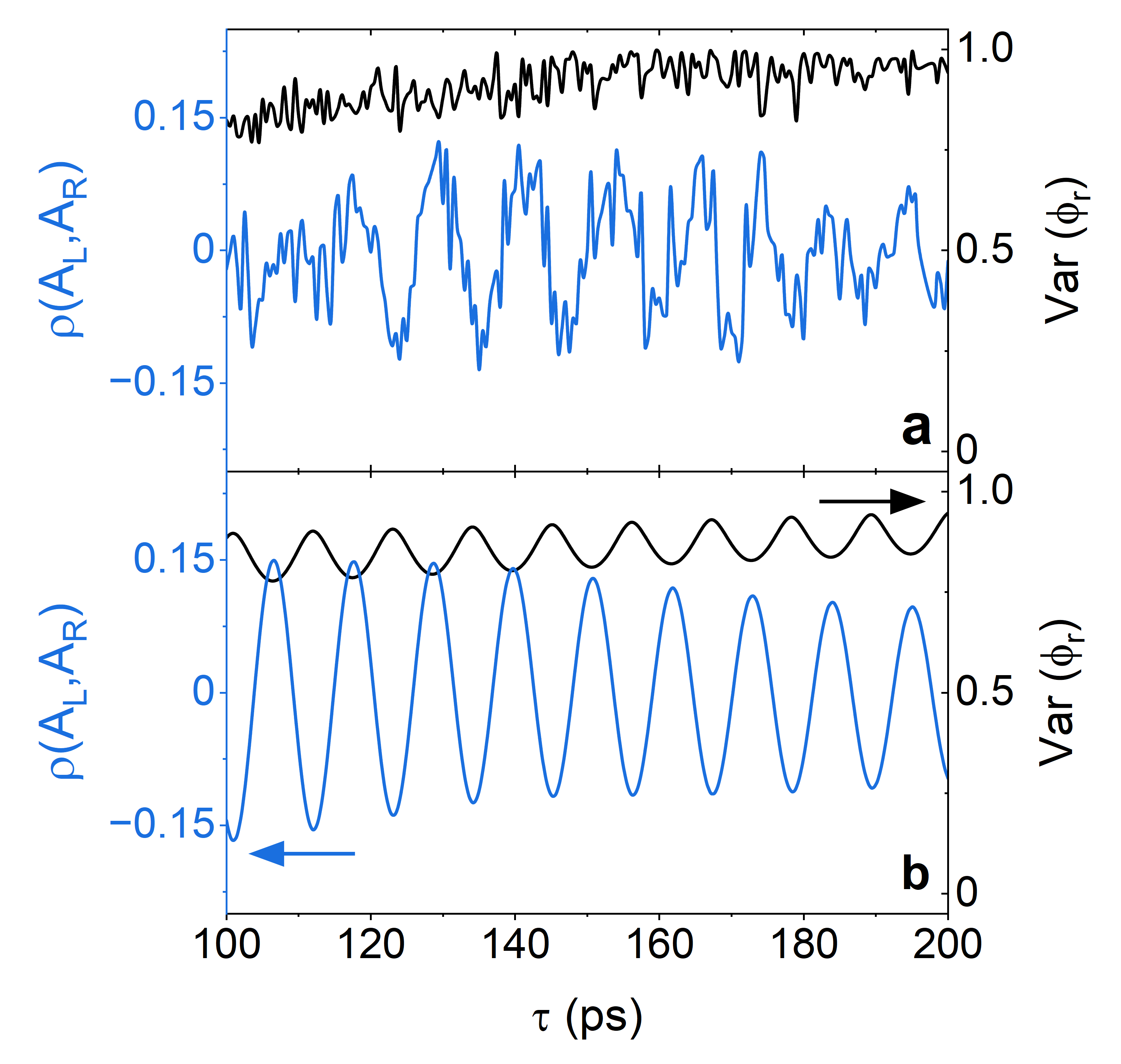}
\caption{\textbf{Long-delay Josephson oscillations at $\Delta E=370\, \mu eV$.} \textbf{a} Amplitude correlation coefficient (blue) and experimental circular variance (black) for long time delays ranging from 100 to 200 ps. \textbf{b} Theoretical prediction for both observables under the same conditions as in \textbf{a}.}\label{fig4}
\end{figure}

Indeed, at long delays the correlation dynamics becomes progressively obscured by dephasing. 
Figures~\ref{fig4}a,b show the measured and simulated $\rho(\tau)$ and $\Var\left(\phi_r(\tau)\right)$ over delays from 100 to 200~ps for the detuned configuration $\Delta E=370~\mu$eV. Experimentally, $\rho(\tau)$ retains discernible oscillations despite the increased noise, whereas $\Var\left(\phi_r(\tau)\right)$ no longer resolves them and approaches the dephased regime of a nearly uniform relative-phase distribution (see Figs.~\ref{fig5}a,b). The dynamics thus remain accessible through the amplitude correlations even when they are no longer visible in the phase statistics, with complete dephasing being reached only beyond 200~ps. The larger visibility of the $\Var\left(\phi_r(\tau)\right)$ oscillations in the simulations may be attributed to the reduced impact of noise in the idealized tight-binding description.

\section*{Discussion}
We have observed Josephson oscillations in a continuously, non-resonantly driven polariton molecule. Delay-dependent amplitude and phase correlations oscillate at a frequency set by the bonding--antibonding splitting $\Delta E$
and lose these oscillations when only the bonding state is occupied, showing that the two modes form a coherent superposition rather than a statistical
mixture.

On the quantum level, Josephson dynamics are best described by statistical distributions in the phase space of relative phase and amplitude imbalance~\cite{boukobza2010nonlinear}, yet experiments have so far probed only discrete points along phase-space trajectories~\cite{albiez2005direct}.
The dense sampling offered by continuous-wave driving and delay-dependent homodyne detection makes these distributions themselves experimentally accessible, including in polariton junctions, where pulsed excitation limits the statistics that can be collected~\cite{abbarchi2013macroscopic, lagoudakis2010coherent,tanese2013polariton,adiyatullin2017periodic}.

More broadly, delay-dependent field correlations provide a general means of uncovering hidden ultrafast dynamics, whose exploration has often led to unexpected discoveries
~\cite{yu2017hidden,barnard2019real,carraro2024solid}.
The oscillations observed here arise from the coupling of two condensates, in contrast to laser oscillations driven by gain dynamics~\cite{fleck1964coupled}, but the same approach can also be applied to ultrafast laser oscillations~\cite{keller2010ultrafast}.
Extending it to molecules of more than two coupled pillars, including their polarization dynamics, will open access to the rich multimode dynamics of complex driven-dissipative systems, inaccessible with  time-averaged measurements.

\section*{Methods}\label{methods}

\subsection*{Sample}

The sample used in this experiment was grown by molecular beam epitaxy and consists of a $5\lambda/2$ GaAs-based microcavity. The cavity contains 12 GaAs quantum wells, each 13~nm thick, embedded between two distributed Bragg mirrors. The top and bottom DBRs comprise 33 and 38 $\mathrm{Al_{0.15}GaAs/AlAs}$ layer pairs, respectively. The sample was etched to define coupled micropillar structures forming polariton molecules. In this work, we focus on polariton dimers composed of two overlapping pillars with a diameter of 6~$\mu$m and a center-to-center distance of 4.5~$\mu$m. The measurements were performed at a position of the sample where the cavity-exciton detuning and the Rabi splitting, with respect to the planar cavity mode, are -14~meV and 15~meV, respectively. The exciton energy in this region of the sample is 1.531~eV. The two micropillars were nonresonantly excited with two cw laser beams at 1.644~eV, each focused to a spot approximately 4~$\mu$m in diameter. To reduce sample heating, the excitation was modulated using an optical chopper operating at 500 Hz with a duty cycle of 50\%.

\subsection*{Experimental set-up}

The sample was cooled to 10 K in a cold-finger flow cryostat. A Mitutoyo 50x microscope objective was used to focus the excitation beams and collect the emitted polariton photoluminescence. The collected emission was then polarization-filtered to select only the horizontally polarized (x-axis) component and then split into two detection channels to simultaneously characterize both micropillars. A spatial filter was introduced in each channel to independently select the emission from either the left or the right site. The spatially filtered signals were subsequently overlapped with a pulsed local oscillator (LO) for homodyne detection. The LO consisted of a train of approximately 7 million pulses, with a duration of 400 fs and a repetition rate of 75 MHz, which determined the quadrature sampling rate. It was adjusted to achieve spatial, spectral, and temporal overlap with the polariton emission in both channels. Its central energy was initially set to 1.5157~eV, while its spectral bandwidth was chosen to cover the emission from both micropillars. This configuration enables simultaneous detection of condensates even when they are energetically detuned.

Following the overlap with the LO, each of the two combined signals was split again into two detection arms. A $\lambda/4$ plate was introduced in one arm of each pair to establish the required relative phase shift and enable the simultaneous measurement of the orthogonal field quadratures $q$ and $p$. The signals were detected using high-speed balanced photodetectors with integrated Si photodiodes and a bandwidth of 100 MHz, forming a 16-port homodyne configuration. This configuration provides simultaneous measurements of the quadrature pairs $(q,p)$ for the left and right polariton condensates. These measurements were subsequently used to reconstruct the Husimi-Q distributions of both condensates and investigate their phase and amplitude correlations.

To resolve the relative dynamics of the two condensates, a variable delay line was introduced in the LO path associated with the left condensate. By varying this delay $\tau$, the quadratures of the left condensate can be sampled at a controlled temporal offset with respect to those of the right condensate. This enabled the reconstruction of the correlations between the two emissions on the picosecond timescales, expected for the polariton dynamics in this sample. The resulting delay-dependent joint distributions in the $(A_L-A_R, \phi_{\mathrm r})$ plane \cite{boukobza2010nonlinear}, where $\left( \phi_{\mathrm{r}}=\phi_{\mathrm{R}}-\phi_{\mathrm{L}}\right)$, quantify the statistical relation between amplitude imbalance and relative phase. 

It is important to note that the absolute value of $\phi_{\mathrm{r}}$ cannot be robustly tracked in the present measurement. Changing the delay introduces an additional optical phase that requires independent calibration, and the resulting phase would further require phase unwrapping over multiple $2\pi$ cycles. Moreover, the phased-averaged polariton emission does not provide a fixed global phase reference between independent acquisitions. Consequently, we focus on the degree of phase localization, $\Var\left(\phi_r\right)$, which is directly encoded in the measured statistics and can be reliably compared as a function of $\tau$.%

\subsection*{Theoretical modeling}

The complete theoretical model used is the following:
\begin{equation}\label{TBGPRDM}
\begin{cases}
i \hbar \frac{\partial}{\partial t} \Psi=H \Psi+ \zeta,\\
\frac{d n_L}{dt}=P_L+\eta(P_L)-Rn_L|\alpha_L|^2-\gamma_{ex}n_L,\\
\frac{d n_R}{dt}=P_R+\eta(P_R)-Rn_R|\alpha_R|^2-\gamma_{ex}n_R
\\
\Psi(0)=\vec 0; \ n_R(0)=0; \ n_L(0)=0.
\end{cases}
\end{equation}
Here, $\Psi=[\alpha_L,\alpha_R]'$ is composed by the two coherent states that describe the condensate in the left and right pillars. Throughout the main text, we denote the amplitudes of the coherent states by $A_{L,R} \equiv |\alpha_{L,R}|$ and their phases by $\phi_{L,R} \equiv \arg \alpha_{L,R}$, so that $\alpha_{L,R} = A_{L,R}\, e^{i\phi_{L,R}}$. The effective Hamiltonian is given by
\begin{equation}\label{Hamilton}
H=
\begin{bmatrix}
\delta-i\gamma_0+g|\alpha_L|^2+\frac{i\hbar Rn_L}{2}  & -J+i\gamma_H\\
-J+i\gamma_H & -\delta-i\gamma_0+g|\alpha_R|^2+\frac{i\hbar Rn_R}{2}
\end{bmatrix}.
\end{equation}

$J$ and $\delta$ denote the tunneling coupling and the reservoir-induced energy detuning between the pillars, respectively (we assume that $\delta$ is mostly due to the contribution of a large inactive reservoir~\cite{lagoudakis2011probing}, so we do not model its dependence on time), while $g$ describes polariton–polariton interactions. The non-Hermitian terms account for polariton losses, $\gamma_0$, and dissipative coupling strength, $\gamma_H$, respectively. 
The terms $Rn_{L,R}$ describe gain due to stimulated scattering from the exciton reservoirs, whose densities are denoted by $n_{L,R}$. The complex Gaussian noise $\zeta$ accounts for spontaneous scattering and satisfies
\begin{equation}\label{noiseac}
\langle d\zeta_j(t)d\zeta_j^*(t)\rangle=kRn_j(t)dt,\qquad j=L,R.
\end{equation}

Following the three experimental configurations, we theoretically investigate the corresponding dynamical regimes. We set $ \hbar=0.658212 \ meV \cdot ps$ , thereby fixing the energy and time units throughout the model. Unless otherwise specified, energy-like parameters are expressed in $meV$, time-like parameters in $ps$, decay rates in $ps^{-1}$, and so on; all remaining parameters are in arbitrary units. Fixed parameters are:
\begin{equation*} \begin{split}
 \qquad \gamma_0=0.085,\qquad
\gamma_{\mathrm{ex}}=0.005, \qquad
g=0.00025,\qquad 
R=10^{-4},\qquad \\
\eta(P):  \qquad\sigma_p=0.05,\qquad
\bar{t}=310,\qquad
\sigma_t^2=100. \qquad \qquad \qquad
\end{split}
\end{equation*}
The parameters specific to each regime are
\begin{itemize}
\item $\Delta E=370~\mu\mathrm{eV}$:

$J=0.087,\qquad
\delta=0.16,\qquad
\gamma_H=0.035,\qquad
P_L=100,\qquad
P_R=50,\qquad
k=1.$

\item $\Delta E=280~\mu\mathrm{eV}$:

$J=0.12,\qquad
\delta=0.08,\qquad
\gamma_H=0.02,\qquad
P_L=100,\qquad
P_R=59,\qquad
k=1.5.$

\item $\Delta E=0~\mu\mathrm{eV}$:

$J=0.15,\qquad
\delta=0.035,\qquad
\gamma_H=0.04,\qquad
P_L=110,\qquad
P_R=79,\qquad
k=1.$

\end{itemize}

The polariton decay rate was estimated from the low-density spectral linewidth (lw) ($\sim0.1\,\mathrm{meV}$) through $\gamma_0=\frac{\mathrm{lw}}{2\hbar}$. $\gamma_H$ was obtained from the linewidth difference between the antibonding and bonding modes,
$\gamma_H=\frac{\mathrm{lw}_1-\mathrm{lw}_0}{4\hbar}.$ 
The tunneling strength $J$ was estimated from the bonding--antibonding energy splitting measured at low density ($P=0.1P_{\mathrm{th}}$), where interactions are negligible and the splitting is $2J$, yielding $J\simeq0.1\,\mathrm{meV}$. 
The energy difference $\delta$ and polariton-polariton interaction strength $g$ were chosen within physically reasonable ranges to reproduce the measured oscillation period; $P_L$ and $R$ to reproduce the measured condensation threshold and have $P_L=100 \sim 4 P_{th}$. $P_R$ is never set to 0, assuming that the exciton reservoir generated by the left pump always extends to the right pillar. The value of $P_R$ is then increased as the experimental right-pump power is increased. Accordingly, $\delta$ decreases as the pump-induced energy difference between the two sites is reduced. $k$ accounts for extra-noise necessary for the dephasing process. A slight variation of $J$ between the different regimes is also allowed to account for pump-induced modifications of the reservoir profile \cite{Galbiati2012} and, consequently, of the effective mode overlap.
Further details on $\eta(P)$ and the simulated measurement process are provided in Supplementary Note 3.

\subsection*{Delay-dependent correlation coefficient}
If we consider two periodic signals, expressed in terms of their Fourier expansions as
\begin{equation}\label{signals}
\begin{split}
x(t)=A_0+\sum_{n=1}^{\infty}[a_n\cos(n\omega_0t)+c_n\sin(n\omega_0t)],
\\
y(t)=B_0+\sum_{n=1}^{\infty}[b_n\cos(n\omega_0t)+d_n\sin(n\omega_0t)],
\end{split}
\end{equation}
their correlation coefficient as a function of the time delay $\tau$ reads
\begin{equation}\label{corrtau}
\rho_{xy}(\tau)=\frac{\sum_n(a_nb_n+c_nd_n)\cos(n\omega_0\tau)+(a_nd_n-c_nb_n)\sin(n\omega_0\tau)}{\sqrt{\sum_n(a_n^2+c_n^2)}\sqrt{\sum_n(b_n^2+d_n^2)}}.
\end{equation}

The delay-dependent correlation coefficient $\rho_{xy}(\tau)$ is a key quantity in signal analysis, and the expression in Eq. \eqref{corrtau} is well established and widely used across different fields of science \cite{goelman2017frequency, raut2019time, leong1992representing}. Here, we exploit this quantity to reveal the underlying ultrafast coherent dynamics of the polaritonic molecule. A more detailed discussion of the physical implications of this expression, which we briefly outline below, as well as its derivation within our formalism, is provided in the Supplementary Note 4.

First of all, it is convenient to emphasize that the presence of additive external noise reduces the amplitude of the possible $\rho_{xy}(\tau)$ oscillations, without changing its frequency. Indeed, we can consider two new signals composed of the previous signals and an additive noisy part, $z(t)=x(t)+\zeta(t)$ and $w(t)=y(t)+\eta(t)$.  The noisy part is represented by samples (at each time instant) of two independent random variables $\eta$ and $\zeta$. Then, the correlation coefficient is renormalized as
\begin{equation}\label{rhonoise}
    \rho_{zw}(\tau)=\frac{\sum_n(a_nb_n+c_nd_n)\cos(n\omega_0\tau)+(a_nd_n-c_nb_n)\sin(n\omega_0\tau)}{\sqrt{2\Var(\zeta)+\left(\sum_n a_n^2+c_n^2\right)}\sqrt{2\Var(\eta)+\left(\sum_n b_n^2+d_n^2\right)}}.
\end{equation}
We now apply Eq.~\eqref{corrtau} to the two-mode configuration. For the sake of
simplicity, we approximate the two signals by their first harmonic and assume them to be
in antiphase. The same qualitative results hold for an arbitrary relative phase (not to
be confused with $\phi_r$) between the two signals (Supplementary Note~4). Neglecting
noise contributions, the amplitudes then read
\begin{equation}\label{twomode}
\begin{split}
    A_R(t) &\simeq A_{0,R}+a_{1,R}\cos(\omega_0 t),\\
    A_L(t) &\simeq A_{0,L}-a_{1,L}\cos(\omega_0 t),
\end{split}
\qquad \omega_0=\frac{\Delta E}{\hbar},
\end{equation}
with $a_{1,R},a_{1,L}>0$. In this case, Eq.~\eqref{corrtau} gives
$\rho_{xy}(\tau)\simeq-\cos(\omega_0\tau)$. Including noise through two independent
Gaussian distributions, $\eta_{L,R}\sim\mathcal N(0,\sigma_{L,R}^2)$
(Supplementary Note~4), Eq.~\eqref{rhonoise} yields
\begin{equation}
    \rho(\tau)=-\frac{a_{1,L}a_{1,R}}
    {\sqrt{\left(a_{1,L}^2+2\sigma_L^2\right)\left(a_{1,R}^2+2\sigma_R^2\right)}}
    \cos(\omega_0\tau)
\end{equation}
With our parameters, we obtain $\rho(\tau)\simeq-0.25\cos(\omega_0\tau)$. This result should be regarded as an approximation that captures the mechanism
underlying the oscillations of $\rho(\tau)$. More accurate results can be obtained by
including higher harmonics in Eq.~\eqref{corrtau}, or by computing $\rho(\tau)$
directly from the numerical solutions, as done in Fig.~\ref{fig3}. 

Finally, we emphasize an important logical implication of Eq. \eqref{corrtau}: the observation of periodic oscillations of $\rho(\tau)$ necessarily implies that the two amplitudes, $A_L(t), \ A_R(t)$, oscillate
coherently at a common frequency, since the $n$-th term in Eq. \eqref{corrtau} vanishes unless both signals have
a nonzero Fourier component at $n\omega_0$. This establishes that the two macroscopically populated modes observed in the spectrum are in a coherent superposition rather than a statistical mixture.

\subsection*{Full amplitude-phase correlation maps}\label{histograms2d}

\begin{figure*}[h]
\centering
\includegraphics[width=1.0\textwidth]{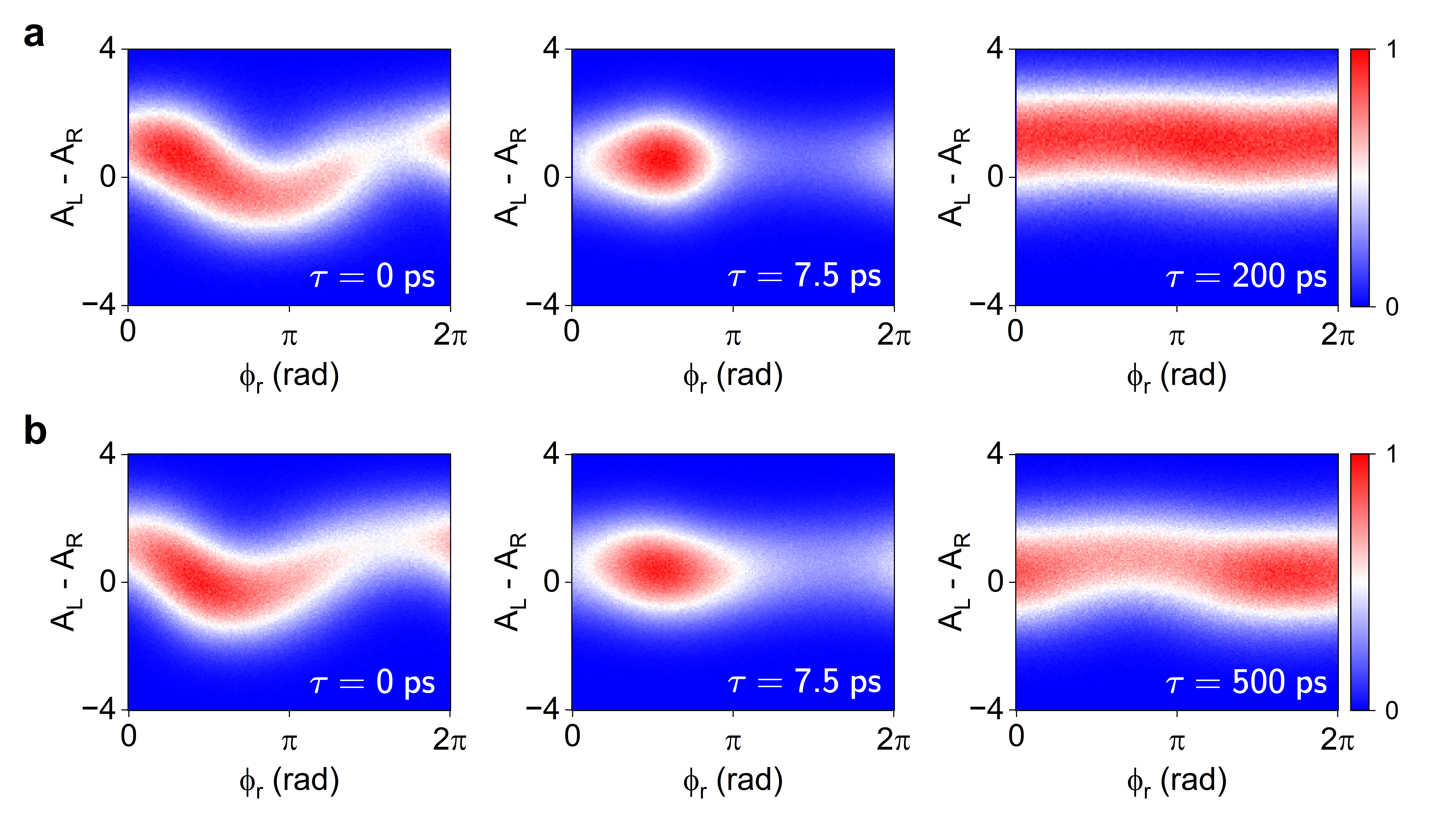}
\caption{\textbf{Amplitude-phase dynamics of the off-resonant case $\Delta E =370\, \mu eV$.} \textbf{a} Experimental 2D histograms of the amplitude difference $\mathrm{\left( A_{L}-A_{R}\right)}$ and the relative phase $\left( \phi_{\mathrm{r}}=\phi_{\mathrm{R}}-\phi_{\mathrm{L}}\right)$ between the left and right condensates at relative time delays of $\tau =\,$0, 7.5 and 200 ps. \textbf{b} Corresponding numerical simulations at $\tau =\,$0, 7.5 and 500 ps }\label{fig5}
\end{figure*}

The homodyne detection technique applied to the cw pump regime guarantees the experimental access to high-quality statistical distributions.
The resulting distributions are shown in Fig. \ref{fig5} for the two-mode configuration with $\Delta E =370\, \mu eV$ and in Supplementary Note 5 for $\Delta E =280\,\mu\mathrm{eV}$ and $\mathcal S$ configurations, where we also interpret them, emphasizing their link with the temporal dynamics. Fig.~\ref{fig5}a displays the experimental distributions at relative delays of $\tau =\,$0, 7.5 and 200~ps, whereas Fig.~\ref{fig5}b corresponds to the numerical results at 0, 7.5 and 500~ps.

At zero delay, the distribution extends over a broad range of $\phi_r$, while at 7.5 ps, it becomes substantially more localized. At longer delay, the distribution becomes nearly uniform in phase, consistent with a dephased signal. The numerical simulations reproduce the same qualitative evolution.

\backmatter

\bmhead{Supplementary information}

A supplementary file is available for this paper.

\section*{Declarations}

\subsection*{Data availability}
The data presented in the main text are available via [Link XXX].

\subsection*{Funding}

The work conducted by the Dortmund group was supported by the QuantERA II Programme, funded by the EU H2020 research and innovation programme, GA No. 101017733 and by the DFG Grant No. 532767301.
Additional support was provided by the ANR Labex GaNext (ANR-11-LABX-0014), the ANR program "Investissements d'Avenir" through the IDEX-ISITE initiative 16-IDEX-0001 (CAP 20-25), the ANR project MoirePlusPlus (ANR-23-CE09-0033), the ANR project "HAWQ" (ANR-25-CE47-7323), and the ANR SFRI project "Graduate Track of Mathematics and Physics" (GTMP) of University Clermont Auvergne. 
The Würzburg team acknowledges financial support from the Deutsche Forschungsgemeinschaft (DFG, German Research Foundation) under Germany's Excellence Strategy – EXC 2147 – Project ID 390858490 and through the project KL 3124/6-1.

\subsection*{Author contributions}

M.A. conceived the experiments. 
S.D., S.B. and S.H. fabricated the sample.
E.R. and J.R. performed the experimental measurements.
E.G., G.M. and D.S developed the theoretical formalism and carried out the numerical simulations.
E.R., E.G., G.M., D.S. and M.A. contributed to the conceptual interpretation of the results and prepared the manuscript. All authors discussed the results, provided critical feedback and contributed to the final revision of the manuscript.

\subsection*{Ethics declarations}
The authors declare no competing interests.



\end{document}


\title[Article Title]{Supplementary: Josephson dynamics in a continuously driven polariton molecule revealed by multiport homodyne detection}


\author*[1]{\fnm{Elena} \sur{Rozas}}\email{elena.rozas@tu-dortmund.de} \equalcont{These authors contributed equally to this work.}

\author[2]{\fnm{Enrico} \sur{Greppi}} \equalcont{These authors contributed equally to this work.}

\author[1]{\fnm{Juliane} \sur{Rütter}}

\author[3]{\fnm{Siddhartha} \sur{Dam}}

\author[3]{\fnm{Simon} \sur{Betzold}}

\author[3]{\fnm{Sven} \sur{Höfling}}

\author[2]{\fnm{Guillaume} \sur{Malpuech}}\email{guillaume.malpuech@uca.fr}

\author[2,4]{\fnm{Dmitry} \sur{Solnyshkov}}

\author[1,5]{\fnm{Marc} \sur{A{\ss}mann}}

\affil*[1]{Department of Physics, TU Dortmund University, 44227 Dortmund, Germany}

\affil[2]{\orgdiv{Institut Pascal, PHOTON-N2},
\orgname{Université Clermont Auvergne, CNRS, Clermont INP},
\orgaddress{\city{Clermont-Ferrand}, \postcode{63000}, \country{France}}}

\affil[3]{Julius-Maximilians-Universität Würzburg, Physikalisches Institut and Würzburg-Dresden Cluster of Excellence ctd.qmat, Lehrstuhl für Technische Physik, Am Hubland, 97074 Würzburg, Germany.}

\affil[4]{Institut Universitaire de France (IUF), 75231 Paris, France}

\affil[5]{Center for Advanced Exploration of Dynamics Across Limits Using Spectroscopy (DAEDALUS), TU Dortmund University, 44227 Dortmund, Germany}




\maketitle
\section*{Supplementary Note 1: Statistical equivalence between experimental and theoretical datasets}
In the experiment, the quadrature sampling rate is set by the LO repetition rate of 75 MHz, corresponding to a time interval of approximately $13.33~\mathrm{ns}$ between successive quadrature measurements. The collected quadratures are then used to reconstruct the phase-space distributions and evaluate the statistical quantities discussed in the main text.
Theoretically, we numerically solve the model presented in the main text over a shorter time interval, $[0; \ 3 \cdot10^4]~\mathrm{ps}$, than that covered by the experiment. Starting from the trajectory $\Psi(t)$, all the discrete points of the numerical solution are used to reconstruct the phase-space distributions and compute the corresponding statistical observables.

The comparison between numerical and experimental statistics relies on the fact that, after an initial transient, the system reaches a self-sustained regime. In the simulations, the condensate initially starts from an empty state, $\alpha_L=\alpha_R=0$, and the polariton population is progressively built up through the coupling with the exciton reservoirs. During this initial stage, lasting typically up to $\sim500 \ ps$, the system is still in a strongly non-stationary regime. After this transient, the system reaches a self-sustained periodic regime, where coherent oscillations  emerge and the dynamics remains stable over the entire simulated time window.
Since the experimental acquisition interval is much longer than the initial transient, at most one experimental point is collected during the latter non-stationary regime. Conversely, the numerical integration samples the transient with many time steps. Although these points represent only a small fraction of the total numerical dataset, they can introduce a bias in the statistical analysis. Therefore, all statistical analysis is performed after discarding the initial transient region. 
After this initial stage, the coherent dynamics is assumed to persist indefinitely without any measurable long-time drift (except the loss of the phase coherence due to the noise). This assumption was verified through extended numerical simulations, with time windows of the order of $1 \mu s$. Consequently, given the large number of data points acquired in both cases, sampling the numerical trajectory with a small time step $dt$ over a shorter time interval provides a statistically equivalent dataset to sampling the experimental dynamics every $13.33~\mathrm{ns}$ over a much longer acquisition time.

To investigate the delay-dependent measurements theoretically, the model is solved only once at zero delay. A finite delay is then introduced by applying a temporal shift to the solution of the left pillar. This procedure reproduces the experimental delay measurements without requiring independent simulations for each delay value.

\section*{Supplementary Note 2: Circular Variance with delay}

While the origin of the $\tau$-oscillations of the correlation coefficient is more direct, and immediately provides a useful link between the oscillations of statistical quantities in the delay domain and the underlying temporal dynamics $\Psi(t)$, the oscillations of $\Var(\phi_r(\tau))$ are more difficult to interpret. In the following, we provide two complementary explanations: the first is qualitative, while the second develops a deeper mathematical analysis within a simplified model.
\subsection*{Effect of the delay on the relative phase: qualitative explanation}
\begin{figure}[t]
  \centering
  \textbf{a}\\
  \includegraphics[width=\textwidth]{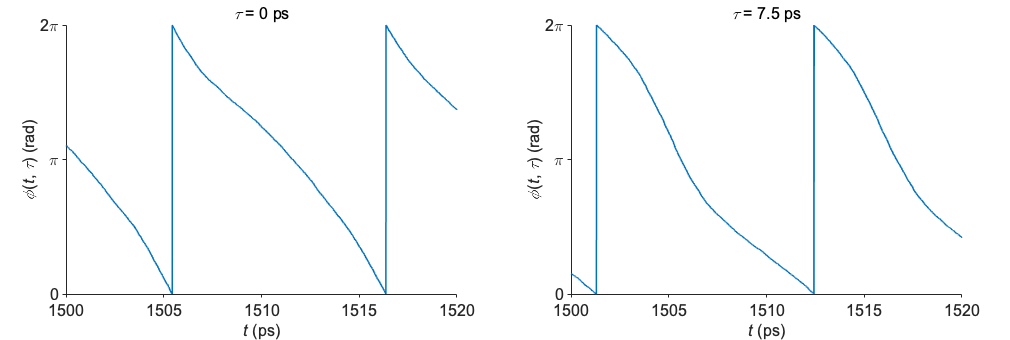}

  \vspace{2mm}

  \textbf{b}\\
  \includegraphics[width=\textwidth]{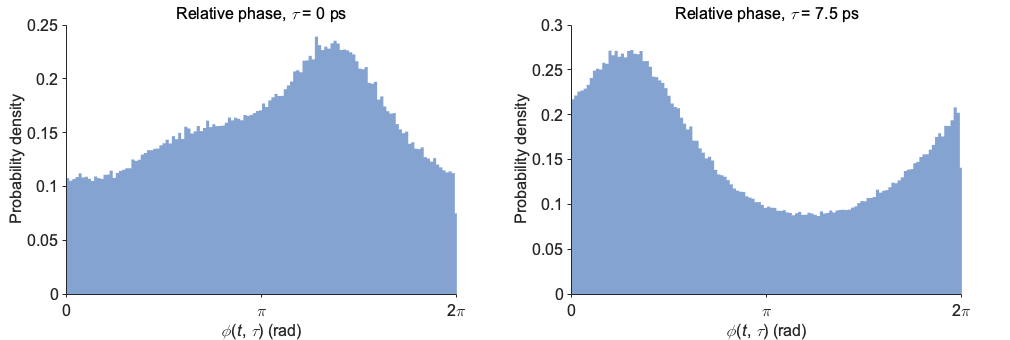}

  \caption{\textbf{Delayed relative phase, $\Delta E = 370~\mu$eV.}
  \textbf{a}, Time evolution of the relative phase
  $\phi_r(t,\tau)=\phi_R(t+\tau)-\phi_L(t)$ for $\tau=0$ and $\tau=7.5$~ps.
  \textbf{b}, Corresponding histograms of $\phi(t,\tau)$. Here, quantum noise is not added a posteriori, in order to emphasize the effect of the delay.}
  \label{fig:phase_tau}
\end{figure}
\begin{figure}[t]
  \centering
  \textbf{a}\\
  \includegraphics[width=\textwidth]{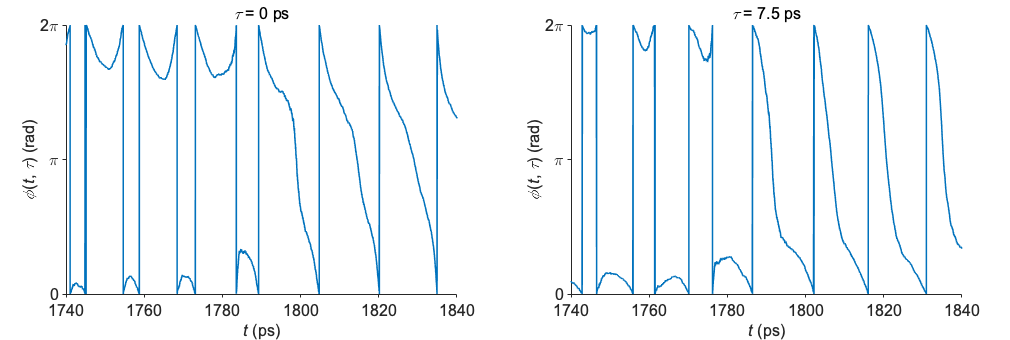}

  \vspace{2mm}

  \textbf{b}\\
  \includegraphics[width=\textwidth]{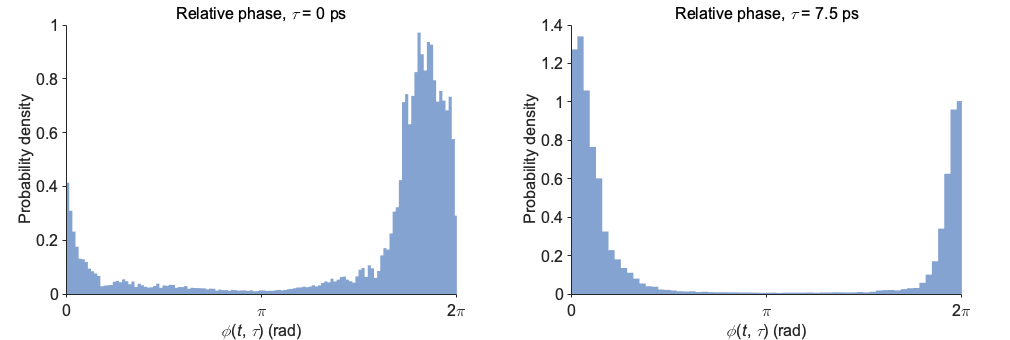}

  \caption{\textbf{Delayed relative phase, $\Delta E = 280~\mu$eV.}
  \textbf{a}, Time evolution of the relative phase
  $\phi_r(t,\tau)=\phi_R(t+\tau)-\phi_L(t)$ for $\tau=0$ and $\tau=7.5$~ps.
  Running and oscillating regimes alternate in time.
  \textbf{b}, Corresponding histograms of $\phi(t,\tau)$.
  The delay $\tau$ changes not only the nonlinear shape of the phase evolution,
  but also the values of the two extrema of $\phi$ in the oscillating regime. Here, quantum noise is not added a posteriori, in order to emphasize the effect of the delay.}
  \label{fig:phase_tau_280}
\end{figure}
For a fixed delay value $\tau$, the corresponding relative phase
$\phi_r(t,\tau)=\phi_R(t)-\phi_L(t+\tau)$ can be visualized and analysed in the
time domain, as shown in Supplementary Figures ~\ref{fig:phase_tau}a and \ref{fig:phase_tau_280}a
for $\Delta E = 370\,\mu\mathrm{eV}$ and $\Delta E = 280\,\mu\mathrm{eV}$, respectively.
To emphasize the effect of the delay, quantum noise is not added a posteriori in
these simulations.
We observe that, as the delay increases from $\tau=0$, the nonlinear character of
the phase evolution becomes progressively more pronounced.
In Supplementary Note~5 we explain that this causes the corresponding phase
distribution to become increasingly localized
(Figs.~\ref{fig:phase_tau}b and \ref{fig:phase_tau_280}b), leading to a significant
reduction in the circular variance. This localization directly follows from the
reduced phase growth rate $\dot{\phi}_r$ over specific phase intervals, according to
the relation between the phase probability density and the time spent by the
trajectory in each region of phase space, $p(\phi_r)\propto 1/|\dot{\phi}_r|$.
The minimum value of the circular variance is reached at $\tau\sim T/2$ (slightly
shifted by $\gamma_H$, see Supplementary Note~6), corresponding to the strongest
nonlinear behaviour in the temporal evolution of the phase. For larger delays, the
trend is reversed: the phase dynamics progressively becomes more linear, the phase
distribution broadens, and the circular variance increases again until $\tau\sim T$.
This behaviour is then periodically repeated with the physical period of Josephson
oscillations.
For $\Delta E = 280\,\mu\mathrm{eV}$, running and oscillating regimes alternate in
time (Fig.~\ref{fig:phase_tau_280}a), and the effect of the delay on the
nonlinearity of the phase evolution is less pronounced. Instead, the delay mainly
modifies the values of the two extrema of $\phi_r$ in the oscillating regime,
resulting in a periodic narrowing and widening of the phase interval explored by
$\phi_r(t,\tau)$, whereas for $\Delta E = 370\,\mu\mathrm{eV}$ the relative phase
continues to explore the entire $[0,2\pi]$ domain.

In the $\mathcal S$ configuration, $\phi_r(t,\tau)$ no longer exhibits coherent temporal oscillations, but only stochastic fluctuations around a stationary value, $\phi_r(t)=\phi^*+\zeta(t)$, where $\phi^*$ is constant and $\zeta$ describes the stochastic fluctuations. The effect of the delay is limited to shifting the constant phase value in the time domain: $\phi^*$ changes with $\tau$, but remains constant in time. Consequently, $\Var(\phi_r(\tau))$ is initially very small and does not display oscillations. It then progressively increases due to noise-induced phase fluctuations, which drive the dephasing mechanism.

In summary, as $\Delta E$ is continuously reduced, the phase evolution progressively changes from a running regime, characterized by a broad phase distribution and large $\Var(\phi_r)$, to oscillating regimes with progressively narrower phase intervals and smaller variance. Finally, for the single mode occupation $\mathcal S$ it switches to an approximately constant value, with small noise-induced fluctuations. Accordingly, $\Var(\phi_r)$ oscillates around larger values for $\Delta E=370\,\mu\mathrm{eV}$, smaller values for $\Delta E=280\,\mu\mathrm{eV}$, and remains initially close to zero for $\mathcal S$.

Then, the dephasing affects all regimes. Indeed, the statistical $\tau$-oscillations rely on the coherence between the delayed left-pillar state $\alpha_L(t+\tau)$ and the right-pillar state $\alpha_R(t)$. As the delay increases, reservoir-induced stochastic fluctuations progressively reduce the correlation between the two fields. Consequently, the phase relation between $\phi_L(t+\tau)$ and $\phi_R(t)$ becomes increasingly uncertain.
As the coherence is lost, the effect of the delay-induced nonlinear evolution of $\phi_r(t,\tau)$, which is responsible for the periodic localization of the phase distribution, becomes progressively less relevant. The dominant contribution becomes the stochastic phase diffusion induced by the reservoir noise, leading to a broadening of the $\phi_r$-distribution. As a result, the amplitude of the $\Var\left(\phi_r(\tau)\right)$ oscillations gradually decreases, while the average value of the circular variance progressively grows and ultimately, it stabilize at the constant value $\Var\left(\phi_r(\tau)\right)\rightarrow1$ corresponding to a uniform phase distribution. The relative phase seems to be less resistent to the dephasing mechanism than the Pearson coefficient of amplitudes, as highlighted in the main text.
\subsection*{Analytical and numerical analysis with a simplified model}
The connection between the oscillations of $\Var(\phi_r(\tau))$ and Josephson oscillations may appear non-trivial, especially in the full theoretical model, which includes several contributions, such as dissipative and reservoir effects. While the previous discussion provides an intuitive qualitative picture, here we provide a mathematical justification by focusing on the conservative model.

We first consider the simplest possible conservative model, including only the tunneling coupling $J$. In this limit, we derive an analytical expression for the circular variance $\Var\left(\phi_r(\tau)\right)$ and prove that Josephson oscillations alone are the key component to generate statistical $\tau$-oscillations. We then progressively introduce additional terms, namely the energy difference $\delta$ and the nonlinear interaction strength $g$, and evaluate the corresponding $\Var\left(\phi_r(\tau)\right)$ numerically.

Let us first consider the simplified conservative model containing only the tunneling contribution:
\begin{equation}\label{simplest}
    i \hbar \partial_t \begin{bmatrix}
        \alpha_L \\ \alpha_R
    \end{bmatrix}= \begin{bmatrix}
        0 & -J \\ -J & 0
    \end{bmatrix}\begin{bmatrix}
        \alpha_L \\ \alpha_R
    \end{bmatrix}; \ \ \Psi(0)=\begin{bmatrix}
        \alpha_L^0 \\ \alpha_R^0
    \end{bmatrix} .
\end{equation}

The solution of this two-mode system is given by
\begin{equation}
\begin{split}
    \alpha_L(t)=\alpha_L^0\cos\left( \frac{J t}{\hbar} \right)+i \alpha_R^0\sin \left( \frac{J t}{\hbar} \right),
     \\ 
     \alpha_R(t)=\alpha_R^0\cos\left( \frac{J t}{\hbar} \right)+i \alpha_L^0\sin \left( \frac{J t}{\hbar} \right) .
\end{split}
\end{equation}

The period of the intensity oscillations $A_{L,R}^2$, which is the same as that of the moduli $A_{L,R}$, is the Josephson period:
\begin{equation}\label{periodJ}
      T=\frac{\pi \hbar}{J}.
\end{equation}

\begin{figure*}[h]
\centering
\includegraphics[width=0.48\textwidth]{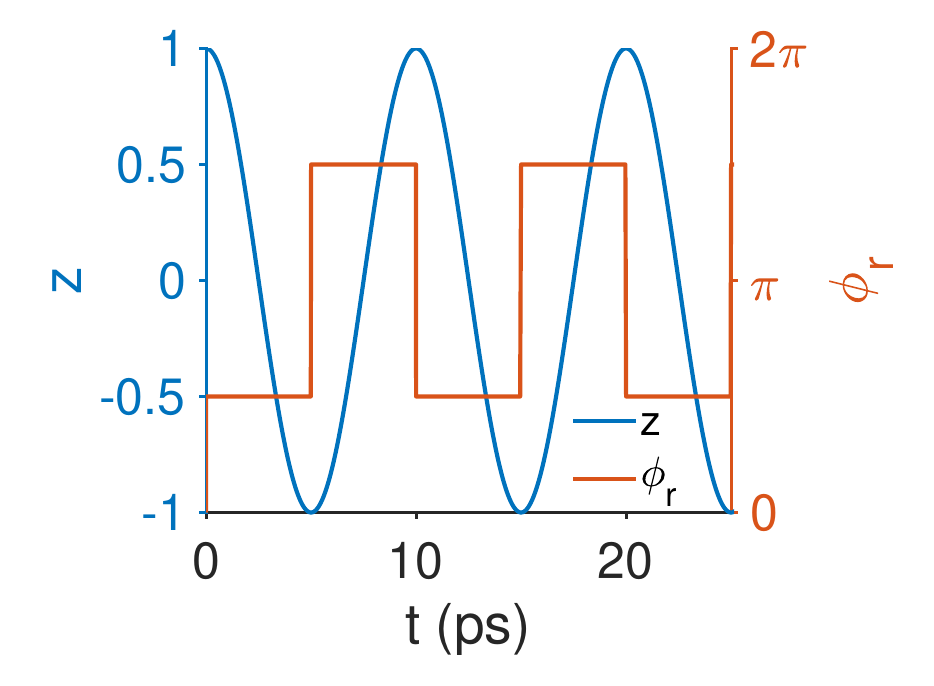}\hfill
\includegraphics[width=0.48\textwidth]{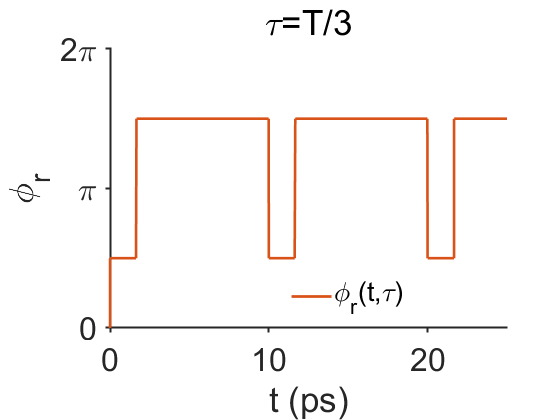}
\caption{Left: Analytical solution of $z(t)$ and $\phi_r(t)$ for eq.~\eqref{simplest}, $J=0.1 \pi \hbar \rightarrow T=10;\ \Psi_0=[1,0]'$. Right: relative phase with same parameters as left, but with a delay $\tau^*=T/3$ in the left pillar, i.e.\ $\phi_{r}(t,\tau=\tau^*)=\phi_R(t)-\phi_L(t+\tau^*)$. Same period, broken symmetry: $\phi_r(\tau^*)$ remains at $3 \pi/2$ over long intervals and at $\pi/2$ over short ones.}\label{figS6}
\end{figure*}

Considering the initial condition $\Psi_0=[1,0]'$, the analytical expression of the circular variance as a function of delay can be obtained. In this simple case, the phases evolve according to
\begin{equation}\label{angoli}
\begin{split}
    \phi_L(t)=
    \begin{cases}
    0 \ \ \  t \in [0, \ \frac{T}{2}] \cup [\frac{3T}{2}, \ 2{T}] \\
    \pi  \ \ \   t \in  [\frac{T}{2}, \ \frac{3T}{2}]
    \end{cases}
    \\
    \phi_R(t)=
    \begin{cases}
    \frac{\pi}{2} \ \ \  t \in [0, \ T]  \\
    -\frac{\pi}{2}  \ \ \   t \in  [{T}, \ {2T}]
    \end{cases},
\end{split}
\end{equation}
and the same behavior is periodically repeated with period $2T$. In figure \ref{figS6} (left panel) we show the analytical solution of the relative phase $\phi_r(t)=\phi_R(t)-\phi_L(t)$ and the population imbalance $z(t)=(A_L(t)^2-A_R(t)^2)/(A_L(t)^2+A_R(t)^2)$ (we recall $A_{L,R}\equiv|\alpha_{L,R}|$). Note that, for these relative quantities, the period is $T$.
Using these expressions and introducing the delay through the shifted phase $\phi_L(t+\tau)$, the circular variance can be calculated analytically.
Starting from its definition, we obtain
\begin{equation*}
\begin{split}
\Var(\phi_r(\tau))=1-|\langle e^{i\phi_r(\tau)}\rangle|=1-|\langle \cos \left(\phi_r(\tau)\right)\rangle+i\langle \sin \left(\phi_r(\tau)\right)\rangle|
\\
=1-\left| \frac{1}{T}\left(\int_0^T\cos(\phi_r(t,\tau))dt+i\int_0^T \sin(\phi_r(t,\tau))dt\right)\right|
\end{split}
\end{equation*}
where, in the last equality, the statistical average has been replaced by the temporal average. The two become equivalent for a sufficiently large number of measurements. Moreover, since the dynamics is periodic with period $T$, the temporal average can be evaluated over a single oscillation period.

From Eq.~\eqref{angoli}, we observe that $\phi_r(t)$ can only take the values $\pm\frac{\pi}{2}$. As a consequence, the cosine term is always zero, and the expression simplifies to
\begin{equation}\label{varconti}
\Var(\phi_r(\tau))=1-\left| \frac{1}{T}\int_0^T\sin(\phi_r(t,\tau))dt\right|.
\end{equation}

Within the time interval $t\in[0,T]$, $\phi_R(t)=\frac{\pi}{2}$ remains constant, whereas $\phi_L(t+\tau)$ depends on the applied delay. This effect is shown in figure \ref{figS6} (right panel) for $\phi_r(t,\tau^*)$. If $\tau\in\left[0,\frac{T}{2}\right]$, the integral becomes
\begin{equation}
\int_0^T\sin(\phi_r(t,\tau))dt=\int_0^{\frac{T}{2}-\tau}\sin\left(\frac{\pi}{2}\right)dt+\int_{\frac{T}{2}-\tau}^T\sin\left(-\frac{\pi}{2}\right)dt=-2\tau,
\end{equation}
which, upon substitution into expression \eqref{varconti}, yields

$$\Var(\phi_r(\tau))=1-\frac{2\tau}{T}=1-\frac{2J}{\pi\hbar}\tau.$$

For $\tau\in\left[\frac{T}{2},T\right]$, the delay shifts the integration interval across two different regions, and the integral must therefore be split accordingly:
\begin{equation}
\int_0^T\sin(\phi(t,\tau))dt=\int_0^{\frac{3T}{2}-\tau}\sin\left(-\frac{\pi}{2}\right)dt+\int_{\frac{3T}{2}-\tau}^T\sin\left(\frac{\pi}{2}\right)dt=2\tau-2T.
\end{equation}
which gives
\begin{equation}
\Var(\phi_r(\tau))=1-\frac{1}{T}|2\tau-2T|=\frac{2J}{\pi\hbar}\tau-1.
\end{equation}

\begin{figure*}[h]
\centering
\includegraphics[width=0.7\textwidth]{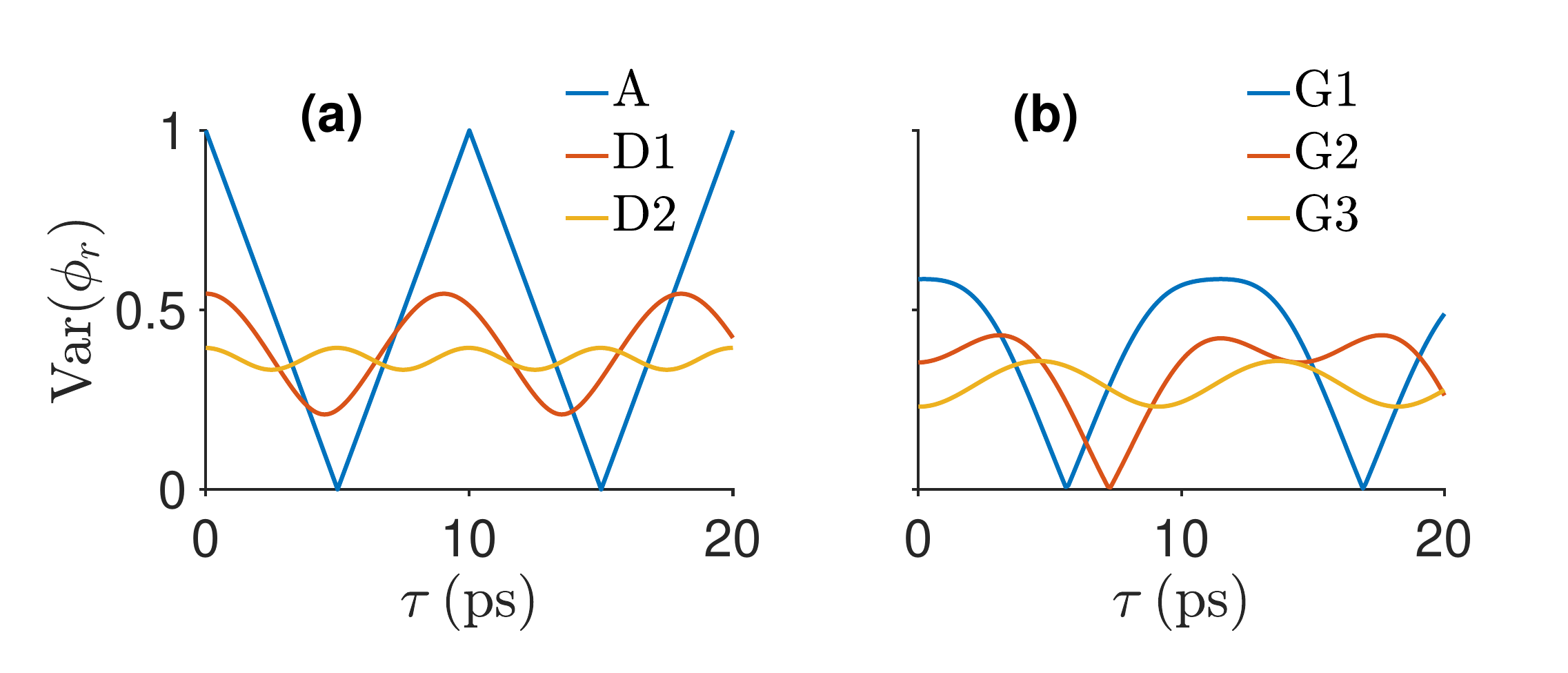}
\caption{$\Var\left(\phi_r\left(\tau\right )\right)$ curves. In all cases, $J=0.1 \pi \hbar; \ \ \Psi_0=[1; \ 0].$
\\
Left panel, impact of $\delta: (A) \ \delta=0$ (analytical solution). $(D1) \ \delta=0.0485\pi \hbar. \ \ (D2) \ \delta=0.1732 \pi \hbar$. \\
Right panel, impact of $g: \ (G1) \ g=0.25 \pi \hbar. \ \ (G2) \ g=0.36\pi \hbar. \ \ (G3) g=0.41 \pi \hbar.$ \\ We numerically verified that the period of $\Var(\phi_r(\tau))$ always coincides with that of the physical oscillations $A_{L,R}(t)$.}\label{figS7}
\end{figure*}

Repeating the same argument over successive intervals of $\tau$, we finally obtain the general expression
\begin{equation}
\Var\left(\phi(\tau)\right)=
\begin{cases}
(2n+1)-\frac{2J}{\pi \hbar} \tau,
\qquad \tau \in [nT,\frac{2n+1}{2}T],
\\
\frac{2 J}{\pi \hbar} \tau-(2n+1),
\qquad \tau \in [\frac{2n+1}{2}T,(n+1)T],
\end{cases}
\end{equation}
with $n\in\mathbb{N}$.
In this limit, the circular variance exhibits a piecewise linear oscillatory behavior, periodically evolving from 1 to 0 and back (blue line in Fig.~\ref{figS7}, panel (a)). The period of $CV(\tau)$ coincides with the Josephson period $T$ given by Eq.~\eqref{periodJ}. The maxima and minima correspond to the points where the first derivative $CV'(\tau)$ changes discontinuously:
\begin{equation} \label{puntiStaz}
  \tau_{max}=nT \qquad \tau_{min}=\frac{2n+1}{2}T . \qquad \ n \in \mathbb N.
\end{equation}
Having established this analytical result, we now turn to progressively more complicated cases, which are investigated numerically.

First, we perform numerical simulations for different initial conditions $\Psi_0\in\mathbb{C}^2$. The results show that the period of $\Var\left(\phi_r(\tau)\right)$ remains unchanged and always coincides with the Josephson oscillation period given by Eq.~\eqref{periodJ}. The only qualitative changes concern the shape and amplitude of the oscillations. As the initial population imbalance decreases, the oscillations of $\Var\left(\phi_r(\tau)\right)$ become progressively smoother, evolving from a piecewise linear behavior toward an approximately sinusoidal dependence with a continuous derivative. The stationary points given by Eq.~\eqref{puntiStaz} remain unchanged. While the minima remain fixed at zero, the corresponding maxima gradually decrease. In the limiting case of an initially balanced population between the two pillars, no Josephson oscillations occur and the circular variance remains constant, $\Var\left(\phi(\tau)\right)=0$. The figure is not shown, but the effect is very similar to that induced by $\delta$ and shown in panel (a) of Fig. \ref{figS7}, with a downward shift such that the minima remain at zero, while the period remains unchanged and coincides with that given by Eq. \eqref{periodJ}.
\\

We next investigate the dependence of $\Var\left(\phi_r(\tau)\right)$ by considering the conservative model \eqref{GPsimple}. Figure~\ref{figS7} shows the corresponding numerical results. We keep $J$ and $\Psi_0$ fixed and first vary the detuning $\delta$ while setting $g=0$ (panel (a)). We then keep $\delta=0$ fixed and vary the interaction strength $g$ (panel (b)).

The period of the circular variance always coincides with the temporal Josephson period $T$ of the physical intensity oscillations $A_{L,R}(t)^2$. We checked this numerically: now, one has to take into account that $T$ depends also on both the energy detuning $\delta$ and the nonlinear interaction strength $g$ ( Eq.~\eqref{periodJ} is no longer valid). 

The effects of $\delta$ and $g$ are qualitatively distinct.
 Increasing the energy detuning $\delta$ progressively reduces the oscillation amplitude while preserving an approximately sinusoidal shape, leading to increasingly smooth oscillations. The stationary points of $\Var\left(\phi_r\left(\tau\right)\right)$, however, remain located as predicted by Eq.~\eqref{puntiStaz}. In contrast, increasing the nonlinear interaction strength $g$ introduces additional nonlinearities that can substantially distort the sinusoidal shape of $\Var\left(\phi_r\left(\tau\right)\right)$ and, for big values, also the position of the stationary points.
\\

In summary, we have shown that the period of $\Var(\phi_r(\tau))$ always coincides with the physical period of the intensity oscillations $A_{L,R}(t)^2$, which is also the period of $\phi_r(t)$. This equivalence was established analytically in a simplified limit case and verified numerically for the general conservative model. We further showed that, as increasing $g$ or $\delta$ drives the system toward self-trapping, the amplitude of the $\tau$-oscillations progressively decreases, eventually vanishing when the underlying physical oscillations disappear.
In future works, it could be interesting to further investigate the shape and values of the circular variance. In particular, comparing the measured $\Var(\phi_r(\tau))$ with simulations could provide a route to more precisely estimate the interaction strength $g$.

\section*{Supplementary Note 3: Details of the Theoretical Methods}\label{sec1}

\subsection*{Pump induced noise}
The model described in the main text is widely employed to investigate driven-dissipative condensates, where fluctuations induced by the environment cannot be neglected. In addition, we introduce stochastic fluctuations of the reservoir pumping, denoted by $\eta(P)$, which constitute the only non-standard ingredient of the model. Numerically, the fluctuation is generated according to the following procedure. Starting from a given time, the value of $\eta(P)$ is kept constant until an update time $t_{\mathrm{new}}$ is reached. At this point, a new fluctuation is sampled from a Gaussian distribution with standard deviation proportional to the square root of the pump intensity,
$
\eta_{new}\sim\sqrt{P} \sigma_p \cdot \mathcal N(0,1),
$
while a new update time is independently generated from the Gaussian distribution $t_{new}\sim\mathcal N(\bar t,\sigma_t^2).$
The sampled fluctuation is then kept constant until the next update event, and the procedure is iterated throughout the simulation.
\\
Although the excitation laser is expected to be highly stable, the stochastic contribution does not model fluctuations of the laser intensity itself. Rather, $P_i$ represents the pumping rate feeding the exciton reservoir, which may fluctuate because of microscopic processes not explicitly included in the model. We emphasize that this additional noise source is not essential for the main conclusions of the present work. Instead, it is introduced to investigate a possible mechanism that could account for the shorter dephasing timescale of the delay-dependent statistical oscillations observed experimentally.

\subsection*{Theoretical modeling of the experimental measurement process}\label{measpro}
While the theoretical description is based on the condensate wavefunction $\Psi$, the experimental observables correspond to quadrature measurements. Therefore, the measurement process must be taken into account when comparing theoretical and experimental results.
\\
The wavefunction $\Psi$ describes the total polariton population inside the photonic molecule, corresponding to a condensate occupation of approximately $|\alpha_L|^2+|\alpha_R|^2 \simeq 10^3$ polaritons. Experimentally, however, only the small fraction of the emitted photons is collected. To account for this difference, we introduce the renormalized wavefunction $\tilde\Psi=\lambda\Psi=
\left[
\tilde\alpha_L,
\tilde\alpha_R
\right],$ where $\tilde\alpha_j=\lambda|\alpha_j|e^{i\theta_j}$. A common value of $\lambda=0.15$ was adopted for all three regimes. This value was chosen based on the experimental estimation of the intracavity polariton population and its comparison with the measured signal.

Since the detected coherent amplitudes are now smaller, quantum fluctuations associated with the measurement process become relevant. 
Coherent states, $\alpha=q+ip$, are the minimum-uncertainty quantum states closest to classical fields. Their quadrature fluctuations satisfy $\Delta q\Delta p=\hbar/2$, with $\Delta q=\Delta p=\sqrt{\hbar/2}$. A coherent state can be visualized as a Gaussian packet in phase space. For a coherent state  $|\alpha\rangle = x_q + i y_p $, the measured quadratures, $q_m, \ p_m$ are distributed as
\begin{equation} \label{measure}
  q_m \sim \mathcal N \left (x_q,\frac{1}{2}\right ), \qquad
p_m \sim \mathcal N \left(y_p,\frac{1}{2} \right),  
\end{equation}
where $\mathcal N(\mu,\sigma^2)$ denotes a normal distribution with mean $\mu$ and variance $\sigma^2$.

For each point of the (renormalized) numerical solution $\tilde\Psi_t=[|\tilde{\alpha}_L\rangle,|\tilde{\alpha}_R\rangle]_t$, we sample the corresponding measured coherent state $\alpha_m$ according to Eq.~\eqref{measure}, thereby mimicking the measurement process: $\alpha_m=q_m+ip_m$. 
This procedure incorporates, a posteriori, the quantum noise intrinsically associated with quadrature detection, enabling a more direct comparison between theoretical and experimental phase-space distributions.

\section*{Supplementary Note 4: Pearson Correlation Coefficient as a function of delay}
\begin{theorem}\label{teocor}

Let $x(t)$ and $y(t)$ be two real-valued periodic signals with a common
period $T=2\pi/\omega_0$, expressed as Fourier series:
\begin{equation}\label{signals}
    \begin{split}
        x(t)=A_0+\sum_{n=1}^{\infty}a_n \cos(n\omega_0t)+c_n\sin(n\omega_0t)
        \\
        y(t)=B_0+\sum_{n=1}^{\infty}b_n\cos(n\omega_0t)+d_n\sin(n\omega_0t)
    \end{split}
\end{equation}
Their correlation coefficient as a function of the time delay
$\tau$, considering $x(t)$ and $y(t+\tau)$, is given by
\begin{equation}\label{corrtau}
    \rho_{xy}(\tau)=\frac{\sum_n(a_nb_n+c_nd_n)\cos(n\omega_0\tau)+(a_nd_n-c_nb_n)\sin(n\omega_0\tau)}{\sqrt{\sum_n a_n^2+c_n^2}\sqrt{\sum_n b_n^2+d_n^2}}
\end{equation}
\end{theorem}
\begin{proof}
By definition, the correlation coefficients between the two signals is 
\begin{equation}\label{defcov}
    \rho_{xy}(\tau)=\frac{Cov\left(x(t),y(t+\tau)\right)}{\sigma_x\sigma_y}
\end{equation}
We start by calculating the average values,
\begin{equation}
    \langle x \rangle=\frac{1}{T}\int_0^Tx(t) dt=A_0; \ \ \ \langle y \rangle=\langle y(t+\tau) \rangle=B_0.
\end{equation}
All the Fourier coefficients doesn't bring any contribution here,
\begin{equation}
    \langle \cos(n\omega_0 t)\rangle=\langle \sin(n\omega_0t)\rangle=0 \ \ \ \forall n>0.
\end{equation}
Then, we can focus on the variances. Starting from the definition of variance, we have
\begin{equation}
    \begin{split}
        \sigma_x^2=\left\langle (x-\langle x \rangle)^2\right\rangle=\left \langle \left( \sum_{n=1}^{\infty} a_n \cos(n \omega_0 t)+c_n\sin (n\omega_0 t)\right)^2\right \rangle
    \end{split}
\end{equation}
The average value of the squared of summation can be significantly simplified by exploiting the following relations:
\begin{equation}
\begin{split}
    \langle\cos(n \omega_0 t)\cos(m \omega_0 t)\rangle=\frac{1}{T}\int_0^T \cos(n \omega_0 t)\cos(m \omega_0 t)=\frac{1}{2}\delta_{nm} \\
    \langle\sin(n \omega_0 t)\sin(m \omega_0 t)\rangle=\frac{1}{T}\int_0^T \sin(n \omega_0 t)\sin(m \omega_0 t)=\frac{1}{2}\delta_{nm} \\
    \langle\sin(n \omega_0 t)\cos(m \omega_0 t)\rangle=\frac{1}{T}\int_0^T \sin(n \omega_0 t)\cos(m \omega_0 t)=0.
    \end{split}
\end{equation}
We finally find
\begin{equation}\label{s1}
     \sigma_x^2=\frac{1}{2} \sum_{n=1}^{\infty}a_n^2+c_n^2.
\end{equation}
In the same way, the variance of the $y(t)$-signal is
\begin{equation}\label{s2}
     \sigma_y^2=\frac{1}{2} \sum_{n=1}^{\infty}b_n^2+d_n^2=\Var(y(t+\tau)).
\end{equation}
The last equality follows from the fact that the delay does not affect the variance of an individual signal.
\\

To calculate the covariance, we can again start from its definition:
$$Cov_{xy}(\tau)=\bigg  \langle \big(x(t)-\langle x\rangle\big)\big(y(t+\tau)-\langle y\rangle \big)\bigg \rangle.$$
To simplify the following calculations, we first redefine the variables as
$$\theta=\omega_0 t; \ \ \ \ \ \ \ \ \epsilon_n=n\omega_0\tau.$$
We have 
\begin{equation}
\begin{split}
    Cov_{xy}(\tau)=\left \langle (x(t)-A_0)(y(t+\tau)-B_0\right \rangle=
    \\
    \sum_{n=1}^{\infty}\sum_{m=1}^{\infty}\bigg\langle \bigg(a_n \cos(n\theta)+c_n \sin(n \theta)\bigg) \bigg(b_n \cos(m\theta+\epsilon_m)+d_m \sin(m \theta+\epsilon_m)\bigg)\bigg\rangle
    \end{split}
\end{equation}
Again, this expression can be significantly simplified by exploiting the relations
\begin{equation}
    \begin{split}
        \langle\cos(n \theta)\cos(m \theta+\epsilon_m)\rangle=\frac{1}{2}\delta_{nm}cos(\epsilon_n)
        \\
        \langle\sin(n \theta)\sin(m \theta+\epsilon_m)\rangle=\frac{1}{2}\delta_{nm}cos(\epsilon_n)
        \\
        \langle\cos(n \theta)\sin(m \theta+\epsilon_m)\rangle=\frac{1}{2}\delta_{nm}sin(\epsilon_n)
        \\
        \langle\sin(n \theta)\cos(m \theta+\epsilon_m)\rangle=-\frac{1}{2}\delta_{nm}sin(\epsilon_n).
    \end{split}
\end{equation}
Finally, we obtain
\begin{equation}
    Cov_{xy}(\tau)=\frac{1}{2}\sum_{n=1}^{\infty}(a_nb_n+c_nd_n)cos(n\omega_0\tau)+(a_nd_n-c_nb_n)sin(n\omega_0\tau).
\end{equation}
Inserting this last expression, together with $\sigma_x, \sigma_y$, eqs \eqref{s1} and \eqref{s2}, leads to \eqref{corrtau}.
\end{proof}
We note that the theorem holds for two arbitrary periodic signals, regardless of their
waveform, provided that the ratio of their periods $T_x/T_y$ is rational, so that a
common fundamental frequency $\omega_0$ exists. With the appropriate mathematical
generalizations (defining the correlation through time averages over $T\to\infty$), the
result extends to aperiodic signals and to irrational ratios $T_x/T_y$: in all cases,
only the frequency components shared by the two signals contribute to
$\rho_{xy}(\tau)$.
\\

Let us now consider the signals in Eq.~\eqref{signals} in the presence of additive noise:
\begin{equation}
    z(t)=x(t)+\zeta(t), \qquad v(t)=y(t)+\eta(t),
\end{equation}
The noisy part is represented by samples (at each time instant) of two random variables $\eta$ and $\zeta$. The correlation coefficient reads
\begin{equation}
\rho(z,v)=
\frac{
\operatorname{Cov}(x,y)+\operatorname{Cov}(x,\eta)
+\operatorname{Cov}(y,\zeta)+\operatorname{Cov}(\zeta,\eta)
}{
\sqrt{\operatorname{Var}(x)+\operatorname{Var}(\zeta)
+2\operatorname{Cov}(x,\zeta)}
\sqrt{\operatorname{Var}(y)+\operatorname{Var}(\eta)
+2\operatorname{Cov}(y,\eta)}
}.
\end{equation}
A common approach is to approximate noise using independent Gaussian random variables. In our system, for instance, the noise associated with the quantum nature of the measurement and the reservoir noise can be modeled as two zero-mean Gaussian random variables, with variances $\sigma_q^2$ and $\sigma_r^2$, respectively, both independent (in good approximation) of the signals and of each other. Thus, assuming
\begin{equation}
\zeta,\eta\sim\mathcal{N}(0,\sigma_q^2+\sigma_r^2),
\qquad \zeta\perp\eta,
\end{equation}
and independent of $x$ and $y$, the correlation coefficient simplifies to
\begin{equation}\label{noisecov}
\rho(z,v)=
\frac{\operatorname{Cov}(x,y)}
{\sqrt{\operatorname{Var}(x)+\operatorname{Var}(\zeta)}
\sqrt{\operatorname{Var}(y)+\operatorname{Var}(\eta)}}.
\end{equation}
In conclusion, we can state that the external noise doesn't change the $\tau$ dependence of $\rho_{xy}(\tau)$, its only effect is to renormalize and rescale $\rho_{xy}(\tau)$, leading for example to the same periodic $\tau-$oscillations, but with decreased amplitudes.

This perspective is particularly useful for visualizing the effect of noise on $\rho(\tau)$. Moreover, it is consistent with theorem \eqref{teocor}: considering the noisy signals directly, the noise contribution is associated with Fourier coefficients that contribute significantly to the denominator, but not to the numerator in \eqref{corrtau}.

Finally, we wish to emphasize a fundamental implication of theorem \ref{teocor}:  if $\rho_{xy}(\tau)$ exhibits periodic oscillations, the two original signals necessarily share coherent oscillations. Indeed, this requires them to possess at least one common non-zero Fourier component at the same frequency $\omega_n^*=n\omega_0$. The relative phase between these signals is reflected in the phase of the corresponding oscillation of $\rho_{xy}(\tau)$, while its amplitude and waveform depends on their Fourier weights.
Moreover, the period of $\rho(\tau)$ is always fixed by the signals
themselves and equal to
\begin{equation}\label{Trho}
    T_\rho=\frac{T}{M},\qquad
    M=\gcd\{\,n:\ (a_n,c_n)\neq0\ \text{and}\ (b_n,d_n)\neq0\,\},
\end{equation}
where $T=2\pi/\omega_0$. In particular, when both signals have a nonzero first harmonic, $M=1$ and $\rho(\tau)$ oscillates exactly with the fundamental
period $T$ of $A_L(t)$ and $A_R(t)$, independently of its waveform. 
\\
On the contrary, the absence of experimentally observable oscillations in $\rho_{xy}(\tau)$ does not necessarily imply that the original signals lack coherent dynamics: the two signals may exhibit coherent oscillations with a common period, but noise contributions may be sufficiently large to suppress the amplitude of the periodic oscillations in $\rho_{xy}(\tau)$ below the experimental detection threshold. Other possibilities corresponding to $\rho_{xy}(\tau)=0$ include strongly chaotic dynamics, or signals with orthogonal frequency components, such as $x(t)=\cos(t)$ and $y(t)=\sin(2t)$. Finally, the signals may simply exhibit stationary, non-oscillatory dynamics.

We now apply these results to our system to identify the dynamics for the two $\Delta E$ and $\mathcal S$ configurations.

\subsection*{Application to the Polariton Molecule }
Equation~\eqref{corrtau} is exact and general. Here we apply it to the polariton molecule,
approximating $A_L(t)$ and $A_R(t)$ by their first harmonic. This approximation is chosen
to best highlight the mechanism linking the temporal oscillations of $A_{L,R}(t)$ to the
oscillations of $\rho(\tau)$ in the delay domain. More accurate results only require
retaining more Fourier components; keeping all of them, for the signals obtained from the
full non conservative model including the reservoir dynamics, is equivalent to the
numerical computation of $\rho(\tau)$ shown in Fig.~3 of the main text.

Within the first-harmonic approximation, the most general form of the two amplitudes
$A_{L,R}\equiv|\alpha_{L,R}|$, with arbitrary relative phase, is
\begin{equation}\label{twomodegen}
\begin{split}
    A_R(t) &\simeq A_{0,R}+a_{1,R}\cos(\omega_0 t+\varphi),\\
    A_L(t) &\simeq A_{0,L}+a_{1,L}\cos(\omega_0 t+\varphi+\pi-\Delta\varphi),
\end{split}
\qquad \omega_0=\frac{\Delta E}{\hbar},
\end{equation}
with $a_{1,R},a_{1,L}\geq0$, where $\Delta\varphi$ measures the deviation of the two first
harmonics from antiphase. Expanding the cosines, the only nonzero Fourier coefficients in
Eq.~\eqref{signals}, with $x=A_R$ and $y=A_L$, are
\begin{equation}
\begin{split}
    a_1&=a_{1,R}\cos\varphi,\qquad\qquad\ \ c_1=-a_{1,R}\sin\varphi,\\
    b_1&=-a_{1,L}\cos(\varphi-\Delta\varphi),\qquad d_1=a_{1,L}\sin(\varphi-\Delta\varphi).
\end{split}
\end{equation}
Hence
\begin{equation}
    a_1b_1+c_1d_1=-a_{1,R}a_{1,L}\cos\Delta\varphi,\qquad
    a_1d_1-c_1b_1=-a_{1,R}a_{1,L}\sin\Delta\varphi,
\end{equation}
while $a_1^2+c_1^2=a_{1,R}^2$ and $b_1^2+d_1^2=a_{1,L}^2$. Using Theorem~\ref{teocor}, we
find
\begin{equation}\label{rhogen}
\begin{split}
    Cov(A_R,A_L(\tau))&=-\frac12 a_{1,R}a_{1,L}\big[\cos\Delta\varphi\cos(\omega_0\tau)
    +\sin\Delta\varphi\sin(\omega_0\tau)\big]
    \\
    Cov(A_R,A_L(\tau))&=-\frac12 a_{1,R}a_{1,L}\cos(\omega_0\tau-\Delta\varphi),\\
    \rho(\tau)&=\frac{2\,Cov(A_R,A_L(\tau))}{\sqrt{a_{1,R}^2}\sqrt{a_{1,L}^2}}
    =-\cos(\omega_0\tau-\Delta\varphi).
\end{split}
\end{equation}
Therefore, the period of the correlation coefficient in the delay domain coincides with
the period of the physical oscillations of the amplitudes, $T=2\pi\hbar/\Delta E$, while
$\Delta\varphi$ rigidly shifts its extrema by $\Delta\varphi/\omega_0$, which is
precisely the time delay with which $A_L$ reaches its minimum after $A_R$ has reached its
maximum.

In general, $\Delta\varphi$ is not fixed by symmetry and must be determined from the full
dissipative dynamics. In the following, for the sake of simplicity, we focus on the
antiphase case, $\Delta\varphi=0$. Nothing prevents this from occurring in dissipative
dynamics; moreover, we can rigorously show that it always holds in the conservative
limit, where the total intensity is conserved, $A_L^2+A_R^2\simeq C$, which is a
reasonable approximation in the sustained driven-dissipative regime, where gain and
losses are balanced. Inserting $A_R(t)$ from Eq.~\eqref{twomodegen} gives
$$A_L=\sqrt{C-[A_{0,R}+a_{1,R}\cos(\omega_0t+\varphi)]^2}; \qquad \text{with }\theta=\omega_0t+\varphi.$$
Thus $A_L$ depends only on $\cos\theta$ and is therefore an even function of $\theta$,
so that its Fourier series contains only $\cos(n\theta)$ terms; moreover, it decreases
when $\cos\theta$ increases, so that its first harmonic has a negative coefficient. The
first harmonics of $A_R$ and $A_L$ are therefore exactly in antiphase.

Here, $\varphi$ (not to be confused with the relative phase $\phi_r$) merely fixes the
origin of time. Since gain and losses are balanced, no time origin is privileged, and
$\varphi$ can be set to zero without loss of generality. Indeed, as shown by
Eq.~\eqref{rhogen}, $\rho(\tau)$ does not depend on $\varphi$: keeping both cosine and
sine terms ($\varphi\neq0$) yields the same result. Setting $\varphi=0$, the amplitudes
reduce to
\begin{equation}\label{twomodein}
    A_R(t)=x(t)\simeq A_{0,R}+a_{1,R}\cos(\omega_0t) \qquad A_L(t)=y(t)\simeq A_{0,L}-a_{1,L}\cos(\omega_0t),
\end{equation}
for which Eq.~\eqref{rhogen} gives $\rho(\tau)=-\cos(\omega_0\tau).$

Now we can include noise contributions. The quantum noise, linked to the measurement process, it's taken into account as expressed in \eqref{measure}. The resulting theoretical statistical distribution of $A_{L,R}$ is a Rice function. In the $A_{L,R}>\frac{1}{2}$ regime, it can be well-approximated by a Gaussian distribution Q:
\begin{equation}
    A_{L,R \ m}= A_{L,R}+Q, \ \ \ \ Q\sim \mathcal N\left(0,\sigma_q^2\right) \ \ \ \ \ \text{with} \ \sigma_q^2=\frac{1}{2}.
\end{equation}
It's reasonable to approximate also the noise contributions of the reservoir with another independent Gaussian distribution $\mathcal N(0,\sigma_{rL,R}^2).$ 
We can use expression \eqref{noisecov}, obtaining,
\begin{equation} \label{rhostar}
    \rho(\tau)=-\frac{a_{1,L}a_{1,R}}
    {\sqrt{\left[a_{1,L}^2+2(\sigma_q^2+\sigma_r^2)\right]\left[a_{1,R}^2+2(\sigma_q^2+\sigma_r^2)\right]}}
    \cos(\omega_0\tau).
\end{equation}
It is clear that the only effect of the external noise is to reduce the amplitude
$|\rho^*|=\frac12\left(\max_\tau\rho-\min_\tau\rho\right)$ of the correlation-coefficient
delay oscillations, without changing their period. 

We now estimate the order of magnitude of each quantity for the
$\Delta E=370~\mu\mathrm{eV}$ case. From the numerical simulations, we can estimate
$a_{1,L}\simeq a_{1,R}\simeq4$. The spontaneous-scattering noise enters the field
equation through the complex Gaussian increments,
$\langle d\zeta_j\,d\zeta_j^*\rangle=kR\,n_j\,dt$. These fluctuations are continuously
reabsorbed by the dynamics, with a relaxation rate of the order of the polariton decay
rate, $\gamma_0=0.085~\mathrm{ps}^{-1}$. The resulting stationary variance of the field
is therefore of order $kR\bar n_{rj}/(2\gamma_0)$, independent of the integration time
step, and only its radial component, i.e.\ about half of it, affects the modulus $A_j$:
\begin{equation}
    \sigma_{r,j}^2\simeq\frac{kR\,\bar n_{rj}}{4\gamma_0},\qquad j=L,R.
\end{equation}
With $\bar n_{rL}\simeq3\cdot10^3$ and $\bar n_{rR}\simeq2\cdot10^3$, this gives
$\sigma_{r,L}^2\simeq0.9$ and $\sigma_{r,R}^2\simeq0.6$. The numerical wavefunction is
rescaled as $\Psi\to\lambda\Psi$, with $\lambda\simeq0.15$, to account for the small
fraction of detected photons. The quantum noise of the measurement, of variance
$\sigma_q^2=1/2$ for the detected field, is not affected by this rescaling; expressed in
the units of the amplitudes considered here, it is therefore enhanced by a factor
$\lambda^{-2}$, giving $\lambda^{-2}\sigma_q^2\simeq22$. The reservoir noise, which is
part of the intracavity field, does not need to be rescaled. The total noise variances
are thus $\sigma_{L,R}^2=\sigma_{r,L,R}^2+\lambda^{-2}\sigma_q^2\simeq23$, dominated by
the quantum detection noise. Inserting these values into Eq.~\eqref{rhostar} yields
$|\rho^*|\simeq0.25$, i.e.
\begin{equation}
    \rho_{xy}(\tau)\simeq-0.25\cos(\omega_0\tau),
\end{equation}
in good agreement with the experimental observations and the numerical computations.
Given the approximations involved, this estimate should be regarded as capturing the
order of magnitude and the mechanism of the reduction, rather than its exact value.

The experimentally
observed and numerically calculated curves of $\rho(\tau)$ do not exhibit purely
sinusoidal oscillations. Indeed, the signals $A_L$ and $A_R$ contain higher-order
Fourier components which, when accounted for in Eq.~\eqref{corrtau}, modify the waveform
of $\rho(\tau)$. The period of $\rho(\tau)$, however, is fixed by \eqref{Trho}. In this particular case, both $A_L, \ A_R$ have a nonzero first harmonic, $M=1$ and $\rho(\tau)$ oscillates exactly with the fundamental
period $T$ of $A_L(t)$ and $A_R(t)$, independently of its waveform. Furthermore, comparing numerical solutions for different values of $\gamma_H$, we observe
that this parameter introduces a small relative phase shift between the two amplitudes (Supplementary Note 6),
which consistently shifts the maxima and minima of $\rho(\tau)$ slightly toward larger
delays as predicted by \eqref{rhogen}.

In the last configuration, $\mathcal S$, we do not observe oscillations in $\rho(\tau)$.
As discussed above, this alone does not allow us to conclude that the system lacks
oscillations. However, several considerations make alternative dynamical scenarios
unlikely.
\\
First, chaotic dynamics are unlikely in a two-pillar configuration. Moreover, chaotic dynamics would not
naturally account for the single-mode spectrum observed experimentally in
configuration~$\mathcal S$.
\\
Second, once gain and losses are balanced, as approximately occurs in the
continuous-wave pumping regime considered here, the total intensity is expected to be
approximately conserved. This constraint makes
dynamics involving independent, orthogonal frequency components, such as
$A_L=A_0+\cos(t)$ and $A_R=B_0-\cos(nt)$ ($n\in\mathbb N$, $n>1$), unlikely. In any case,
even if these considerations were not accurate, none of these dynamics would correspond
to coherent oscillations between the two modes.
\\
Finally, it is also unlikely that noise alone suppresses the oscillations of
$\rho_{xy}(\tau)$ below the experimental detection threshold, since its contribution is
expected to be comparable across the different configurations. This is demonstrated in
the following subsection.
\\
Taken together, these considerations make a stationary state the most plausible
explanation of the constant $\rho(\tau)$ for configuration~$\mathcal S$, with both signals
exhibiting only stochastic fluctuations around constant mean values,
$A_L(t)=A_0+\eta_L(t)$ and $A_R(t)=B_0+\eta_R(t)$. This interpretation is also supported by
our numerical simulations and by the experimentally measured spectrum.

More generally, the delayed correlation coefficient $\rho(\tau)$ provides a powerful tool for
detecting ultrafast dynamics, particularly when combined with complementary observables
such as the experimentally measured spectrum. The observation of two macroscopically
occupied modes alone does not establish the presence of coherent oscillations, but merely
suggests their possible existence, as the two modes may also occupy a mixed state rather
than a coherent superposition. By contrast, periodic oscillations in $\rho(\tau)$ provide
direct evidence of shared coherent dynamics, thereby confirming this interpretation.
Conversely, the absence of such oscillations is not, by itself, sufficient to rule out
physical oscillations of the two signals in the time domain. However, when combined with
spectral information and the physical constraints of the system, it can still provide
compelling evidence about the underlying dynamics.

\subsection*{Detuning and noise in $\rho(\tau)$: a linear analysis}
Here, we estimate how the oscillation amplitude of $\rho(\tau)$, in the presence of
noise, depends on the detuning $\delta$, showing that a smaller $\delta$ does not imply a
smaller correlation amplitude, but rather the opposite. This demonstrates that the
absence of oscillations of $\rho(\tau)$ in configuration~$ S$ is not due to an
experimental detection limit.

We consider the linear, conservative problem described by the Hamiltonian $H$ introduced in the main text,
\begin{equation}
    i\hbar \frac{\partial \Psi}{\partial t} = H\Psi, \qquad
    H=\begin{bmatrix} +\delta & -J \\ -J & -\delta \end{bmatrix}, \qquad
    \Psi(0)=\begin{bmatrix} \alpha_{L}^0 \\ \alpha_{R}^0 \end{bmatrix}.
\end{equation}
For the sake of compactness, in what follows we consider an initial condition with zero relative phase and maximal population imbalance: $\psi(0)=[\sqrt N, 0].$
Since $H^2=\Omega^2\,\mathbb{I}$, with $\Omega=\sqrt{\delta^2+J^2}$, the propagator is $e^{-iHt/\hbar}=\cos(\Omega t/\hbar)\,\mathbb{I}-i\,\Omega^{-1}\sin(\Omega t/\hbar)\,H$, and setting $\omega=2\Omega/\hbar$ the exact solution reads
\begin{equation}
    \alpha_L(t)=\sqrt{N}\,e^{-i\omega t/2}\left(A+B\,e^{i\omega t}\right),
    \qquad
    \alpha_R(t)=\frac{J\sqrt{N}}{2\Omega}\,e^{-i\omega t/2}\left(e^{i\omega t}-1\right),
\end{equation}
with $A=\tfrac{1}{2}(1+\delta/\Omega)$ and $B=\tfrac{1}{2}(1-\delta/\Omega)$. The moduli are
\begin{equation}
\begin{split}
    A_L(t) = \sqrt{N}\sqrt{\left(A+B\cos\omega t\right)^2+B^2\sin^2\omega t},
    \\
    A_R(t) = \frac{J\sqrt{N}}{2\Omega}\sqrt{\left(1-\cos\omega t\right)^2+\sin^2\omega t}.
    \end{split}
\end{equation}
Neglecting the quadrature terms $\propto\sin^2\omega t$ under the square roots, and noting that $A+B\cos\omega t\geq A-B=\delta/\Omega>0$ and $1-\cos\omega t\geq 0$, so that the square roots can be taken without absolute values, we obtain
\begin{equation}\label{approx}
    A_L(t) \simeq \sqrt{N}\left(A+B\cos\omega t\right),
    \qquad
    A_R(t) \simeq \frac{J\sqrt{N}}{2\Omega}\left(1-\cos\omega t\right).
\end{equation}
This approximation preserves the exact maxima and minima of both moduli, and hence
their oscillation ranges, $\sqrt N(1-\delta/\Omega)$ and $J\sqrt N/\Omega$, which both
increase monotonically as $\delta$ decreases. It only modifies the waveform between the
extrema, slightly overestimating the first-harmonic amplitudes, and therefore does not
affect their qualitative dependence on $\delta$. The following considerations are thus
unaffected by the relative error introduced by this approximation.

We now examine how the amplitude $|\rho^*|$ of the correlation oscillations depends on the detuning $\delta$.
Assuming equal noise in the two signals, $\sigma_L=\sigma_R=\sigma$, we obtain
\begin{equation}
    \rho\left(\tau\right)\simeq-\frac{\cos(\omega\tau)}{\sqrt{\left(1+2\sigma^2/a_1^2\right)\left(1+2\sigma^2/b_1^2\right)}},
\end{equation}
where $a_1=\sqrt N\,(\Omega-\delta)/(2\Omega)$ and $b_1=J\sqrt N/(2\Omega)$ are the
amplitudes of the oscillating terms of $A_L$ and $A_R$ in Eq.~\eqref{approx}.
 Introducing the noise-to-signal ratio $s=\sigma^2/N$, the correlation coefficient takes the form $\rho\simeq-|\rho^*|\cos(\omega\tau)$, with amplitude
\begin{equation}\label{rhostardelta}
     |\rho^*|=\left[\left(1+\frac{8\Omega^2}{(\Omega-\delta)^2}\,s\right)\left(1+\frac{8\Omega^2}{J^2}\,s\right)\right]^{-1/2}.
\end{equation}

For small detuning, $x=\delta/J\ll1$, we have $\Omega/J=\sqrt{1+x^2}=1+O(x^2)$ and, using
$(\Omega-\delta)(\Omega+\delta)=J^2$, $\Omega/(\Omega-\delta)=\Omega(\Omega+\delta)/J^2=1+x+O(x^2)$.
The two factors in Eq.~\eqref{rhostardelta} then become
\begin{equation}
    1+\frac{8\Omega^2 s}{(\Omega-\delta)^2}\simeq(1+8s)\left(1+\frac{16s}{1+8s}\,x\right),
    \qquad
    1+\frac{8\Omega^2 s}{J^2}\simeq1+8s,
\end{equation}
and expanding $|\rho^*|$ to first order in $x$ yields
\begin{equation}
    |\rho^*|\simeq\frac{1}{1+8s}\left(1-\frac{8s}{1+8s}\,\frac{\delta}{J}\right)+O\!\left(\frac{\delta^2}{J^2}\right).
\end{equation}
At zero detuning, $\delta=0$, the oscillation amplitude is $|\rho^*_0|=1/(1+8s)$, which
tends to unity in the low-noise limit $s\to0$ and decays as $|\rho^*_0|\simeq1/(8s)$ for
strong noise, $s\gg1$. For any finite noise level $s>0$, however small, a weak detuning,
$\delta\neq0$, reduces the amplitude linearly in $\delta/J$, with relative slope
$8s/(1+8s)$; only in the strictly noiseless limit $s\to0$ the amplitude $|\rho^*|$ becomes
insensitive to an increasing detuning.

For large detuning, $y=J/\delta\ll1$, we have
$\Omega/J=(\delta/J)\sqrt{1+y^2}=(\delta/J)\left[1+O(y^2)\right]$ and, using again
$(\Omega-\delta)(\Omega+\delta)=J^2$,
$\Omega/(\Omega-\delta)=\Omega(\Omega+\delta)/J^2=2(\delta/J)^2\left[1+O(y^2)\right]$.
Provided that also $s(\delta/J)^2\gg1$, the two factors in Eq.~\eqref{rhostardelta} then become
\begin{equation}
    1+\frac{8\Omega^2 s}{(\Omega-\delta)^2}\simeq32s\left(\frac{\delta}{J}\right)^4,
    \qquad
    1+\frac{8\Omega^2 s}{J^2}\simeq8s\left(\frac{\delta}{J}\right)^2,
\end{equation}
and to leading order in $y$ we obtain
\begin{equation}
    |\rho^*|\simeq\frac{1}{16s}\left(\frac{J}{\delta}\right)^3+O\!\left(\frac{J^5}{\delta^5}\right).
\end{equation}
A uniform approximation, valid for $\delta\gg J$ at any noise level, is obtained by
retaining the leading term of each factor together with the unit term,
\begin{equation}
    |\rho^*|\simeq\left[\left(1+32s\left(\frac{\delta}{J}\right)^4\right)\left(1+8s\left(\frac{\delta}{J}\right)^2\right)\right]^{-1/2}.
\end{equation}
For a fixed noise level $s>0$, the oscillation amplitude therefore decays as
$(J/\delta)^3$ and vanishes for $\delta/J\to\infty$, whereas for a fixed detuning it
recovers unity in the noiseless limit $s\to0$. When both limits are taken, the outcome is
controlled by the combination $s(\delta/J)^4$: the amplitude tends to unity if
$s(\delta/J)^4\to0$ and vanishes if $s(\delta/J)^4\to\infty$.

In summary, the sensitivity of the correlation amplitude to noise increases with the detuning: for a given noise level, a larger detuning always yields a smaller $|\rho^*|$. This allows us to rule out an enhanced sensitivity to noise as the origin of the absence of $\rho(\tau)-$oscillations in the single-mode configuration $S$. Indeed, the experimentally investigated configurations with larger detuning $\delta$ display clear oscillations, with $|\rho^*|\simeq0.25$, whereas configuration S, despite its smaller detuning, shows no observable oscillations. Since a smaller detuning would make the $\rho(\tau)-$oscillations more robust against noise. Therefore, the suppression of these oscillations observed in configuration $S$ cannot be explained by this mechanism.

\section*{Supplementary Note 5: 2D Phase space statistical distribution} \label{SphaseSpace}
Supplementary Figures \ref{figS3} and \ref{figS2} compare the theoretical and experimental phase-space distributions for the $\Delta E=280~\mu\mathrm{eV}$ and $\mathcal S$ regimes, respectively. Together with the $\Delta E=370~\mu\mathrm{eV}$ case presented in the main text, these distributions can now be interpreted based on the numerical simulations reported in Supplementary Note 7. However, before to analyze them, we think it can be useful to emphasize the general link between temporal dynamics and statistical distributions.
\subsection*{Link between the phase-space distribution and the temporal dynamics}\label{link}
The phase-space $(\phi_r,A_L-A_R)$ distribution can be a powerful tool because it can be directly linked to the temporal dynamics. Therefore, one can not only compare theoretical predictions with experimental measurements but also identify qualitatively different dynamical regimes of the system just by analyzing the experimentally measured phase-space distribution.

This link can be well explained by using first a simplified conservative model without stochastic terms:
\begin{equation}\label{GPsimple}
\begin{split}
    i \hbar \frac{d\Psi}{dt}=H \Psi; \ \ \ \Psi(0)=\begin{bmatrix}
        \alpha_L^0 \\ \alpha_R^0
    \end{bmatrix}. \\
    H= \begin{bmatrix}
\delta+g|\alpha_L|^2 & -J \\
-J & -\delta+g|\alpha_R|^2 \\
\end{bmatrix}.
\end{split}
\end{equation}
This is the standard GP-model for a bosonic Josephson junction. Depending on the parameters, one can identify different regimes. Here, to explain the distributional-temporal link, we focus on two opposite regimes for the relative phase $\phi_r$: the oscillating regime, showed in Supplementary Figure \ref{figS5}, and the running regime, in Supplementary Figure \ref{figS4}. 
\\

In the so called oscillating regime, $\phi_r(t)$ oscillates between two limiting values $a,b \in [-\pi,\pi]$, while in the running regime it monotonically increases in time, exploring the entire phase domain. Due to the periodicity of the phase variable, values exceeding $\pi$ are mapped back to $-\pi$ in the interval $[-\pi,\pi]$.
\begin{figure*}[h]
\centering
\includegraphics[width=0.7\textwidth]{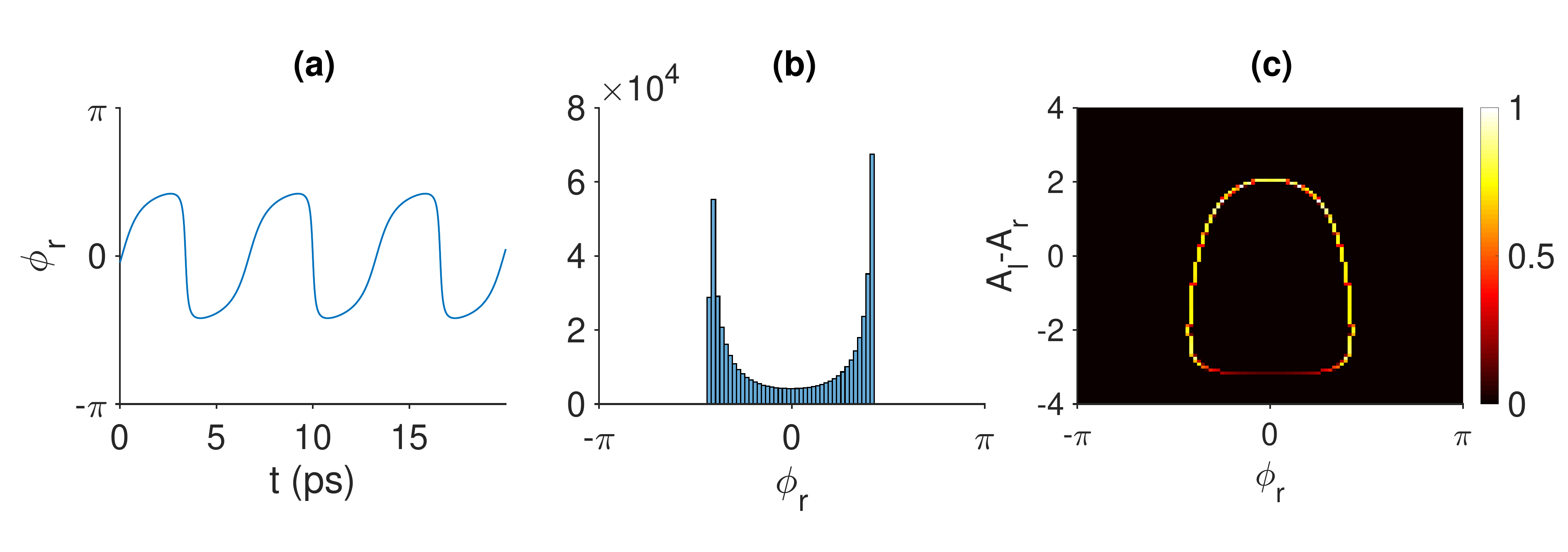}
\caption{ Visualization of the link between the temporal dynamics and the $\phi_r$ statistical distribution in the oscillating regime.  $ J=0.3; \ \delta=0.09; \ g=2 \cdot 10^{-4}. \ \Psi_0=[3+i; \ \ 1+0.5i].$  (a) temporal evolution of the relative phase $\phi_r(t)$. (b) Corresponding $\phi_r$-histogram. (c) Phase space $(\phi_r; A_L-A_R)-$ distribution.}\label{figS5}
\end{figure*}
\begin{figure*}[h]
\centering
\includegraphics[width=0.7\textwidth]{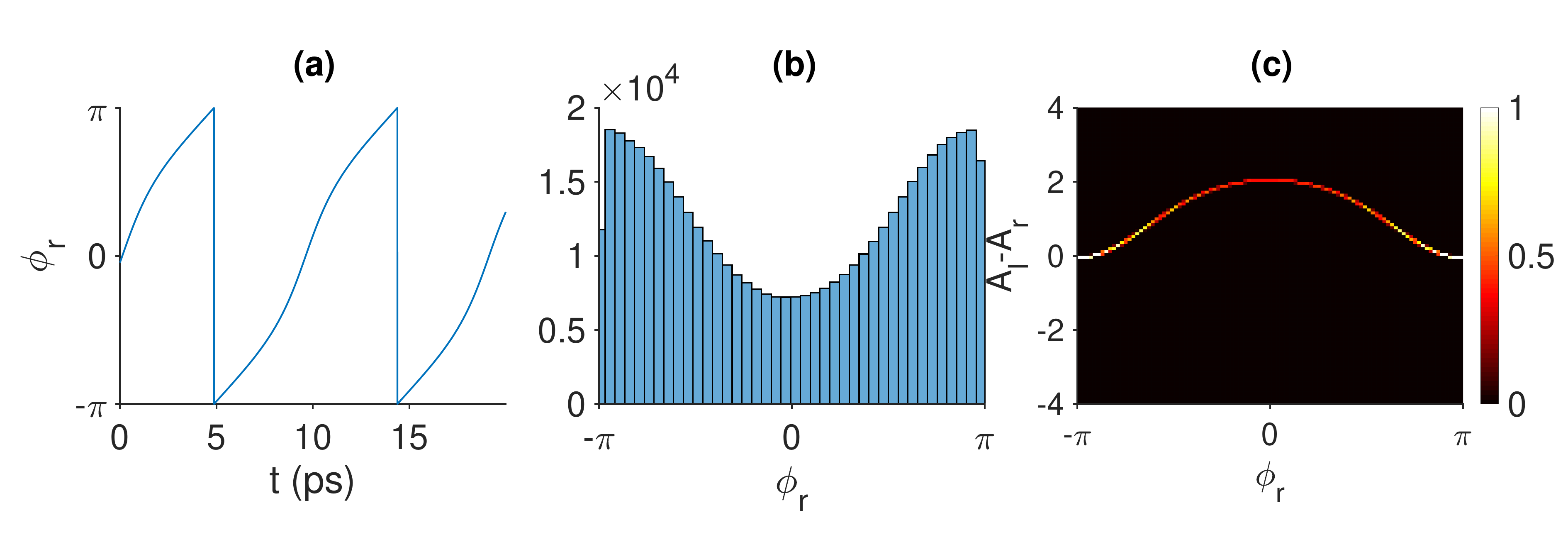}
\caption{ Visualization of the link between the temporal dynamics and the phase distribution in the running regime. $ J=0.1; \ \delta=0.15; \ g=0.025.\ \Psi_0=[3+i; \ \ 1+0.5i].$  (a) temporal evolution of the relative phase $\phi_r(t)$. (b) Corresponding $\phi_r$-histogram. (c) Phase space $(\phi_r; A_L-A_R)-$ distribution.}\label{figS4}
\end{figure*}
In the first case, the corresponding phase distribution is localized within an interval $[a,b] \subset [-\pi, \pi]$ (in this particular case shown in Supplementary Figure \ref{figS5}, the interval is slightly smaller than $[-\frac{\pi}{2},\frac{\pi}{2}]$), reflecting the limited region explored by the dynamics. Conversely, as shown in Fig.~\ref{figS4}, when $\phi_r(t)$ continuously spans the whole phase domain, the resulting distribution extends over the full interval $[-\pi, \,\pi]$. 

However, the distribution is not necessarily uniform, since it also contains information about the nonlinearity of $\phi_r(t)$.
More generally, the probability density in phase space is determined by the time spent by the trajectory in each phase interval. In the running regime, it is inversely proportional to the local phase growth,
$P(\phi_r)\propto \frac{1}{\dot{\phi_r}(t)},$
and therefore directly reflects the nonlinear temporal evolution of the dynamics.  If the phase evolves rapidly over the interval $[a,b]$ and more slowly over $[-\pi,a]\cup[b,\pi]$, the system spends proportionally more time in the latter region. Consequently, the phase-space distribution is enhanced over $[-\pi,a]\cup[b,\pi]$. This effect is well shown in Fig.~\ref{figS4}.
In the limit of weak nonlinearities, $\phi_r(t)$ approaches a linear evolution, $\dot \phi_r(t) \simeq c$ and the corresponding phase distribution becomes approximately uniform over the whole interval $[-\pi,\pi]$. Conversely, when the nonlinear contribution becomes more significant, the reduced phase growth rate over a specific interval leads to a stronger localization of the distribution and the appearance of more pronounced peaks.
\subsection*{Interpretation of the phase-space distributions in the three dynamical regimes}
Now we can discuss the 2D phase space statistical distributions, shown in Supplementary Figures \ref{figS3} and \ref{figS2} for the $\Delta E=280~\mu\mathrm{eV}$ and $\mathcal S$ regimes, and in the main text for the $\Delta E=370~\mu\mathrm{eV}$ .
\begin{figure*}[h]
\centering
\includegraphics[width=0.8\textwidth]{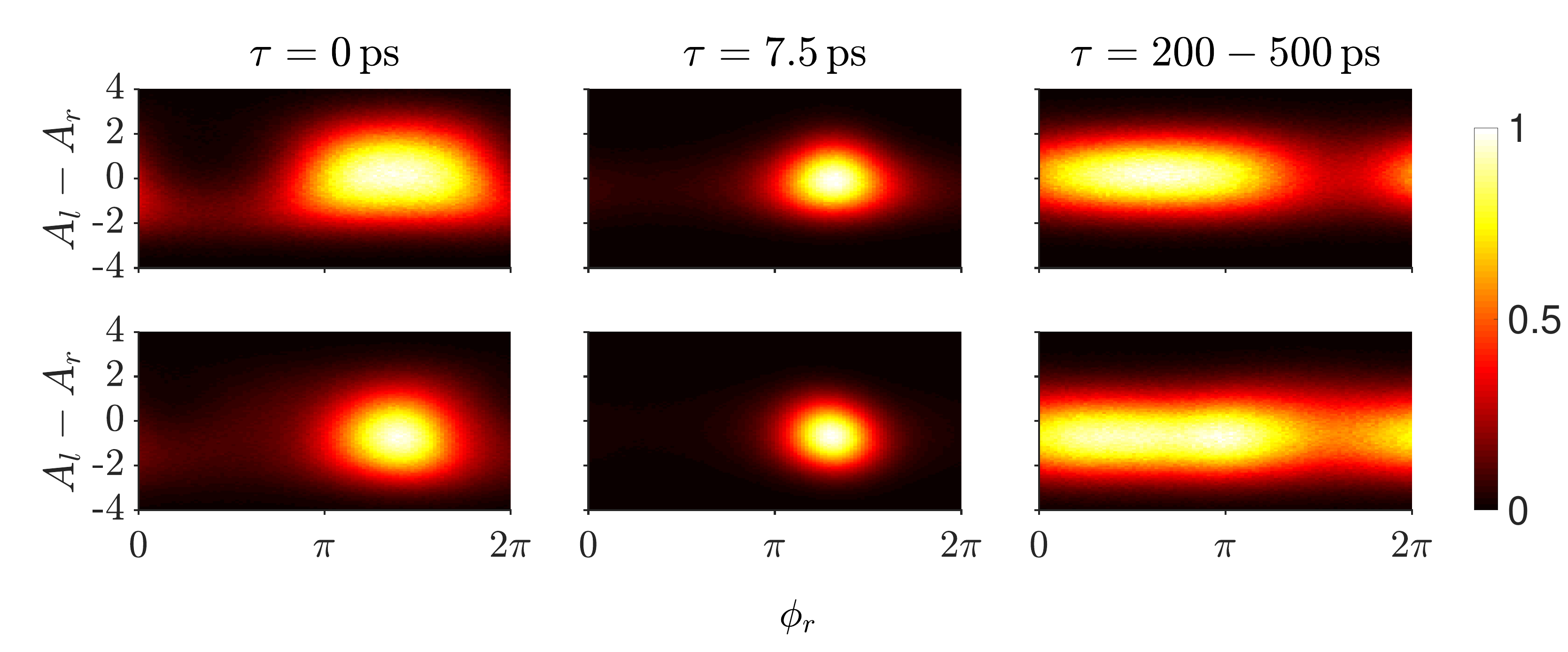}
\caption{\textbf{Amplitude-phase dynamics of the off-resonant case $\Delta E =280\, \mu eV$.} \textbf{Upper panel} Experimental 2D histograms of the amplitude difference $\mathrm{\left( A_{L}-A_{R}\right)}$ and the relative phase $ \phi_{\mathrm{r}}$ between the left and right condensates at relative time delays of $\tau =\,$0, 7.5 and 200 ps. \textbf{Lower panel} Corresponding numerical simulations at $\tau =\,$0, 7.5 and 500 ps. }\label{figS3}
\end{figure*}

\begin{figure*}[h]
\centering
\includegraphics[width=0.8\textwidth]{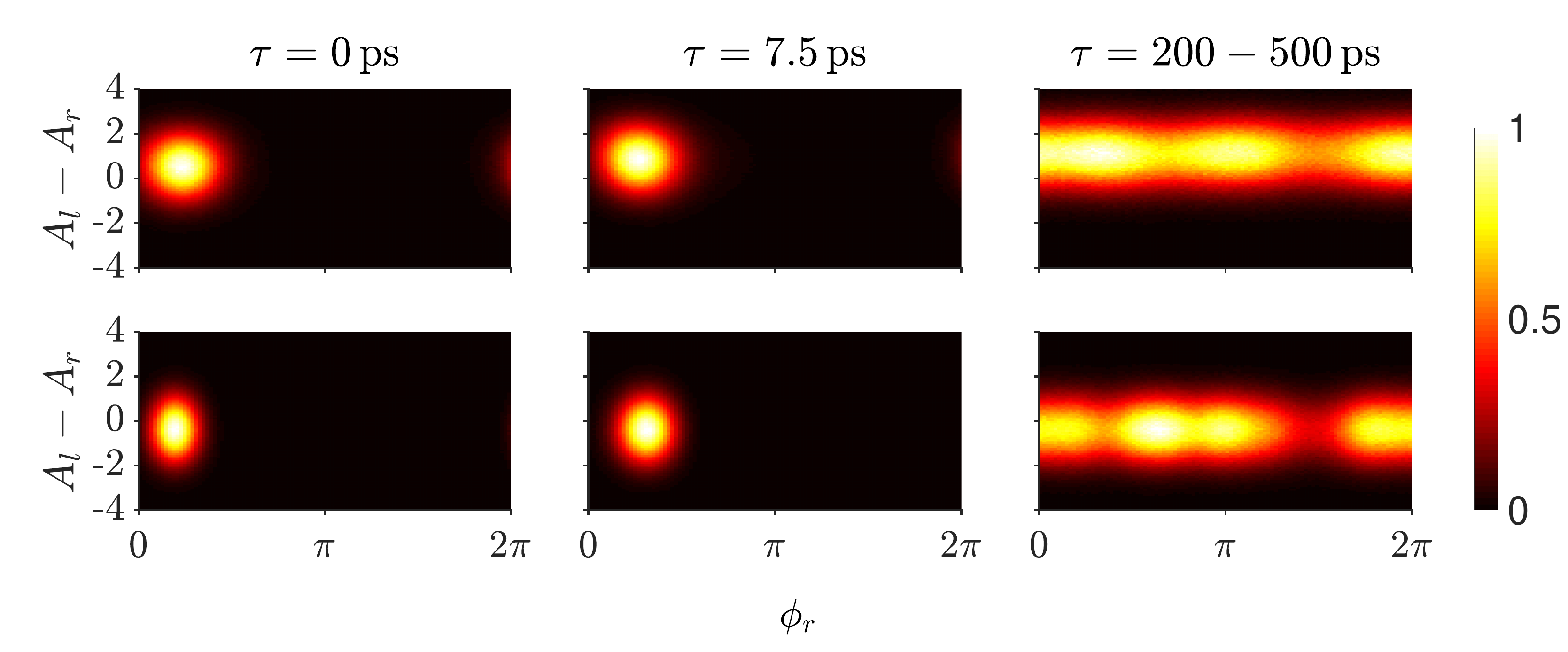}
\caption{\textbf{Amplitude-phase dynamics of the in-resonant case $S$.} \textbf{Upper panel} Experimental 2D histograms of the amplitude difference $\mathrm{\left( A_{L}-A_{R}\right)}$ and the relative phase $ \phi_{\mathrm{r}}$ between the left and right condensates at relative time delays of $\tau =\,$0, 7.5 and 200 ps. \textbf{Lower panel} Corresponding numerical simulations at $\tau =\,$0, 7.5 and 500 ps. }\label{figS2}
\end{figure*}

For the $\Delta E=370~\mu\mathrm{eV}$ case (shown in the Methods in the main text), the relative phase is clearly in the running regime. This distribution indeed closely resembles the configuration of the conservative toy model shown in Supplementary Figure ~\ref{figS4}, where a probability-weighted trajectory explores the entire domain $[0,2\pi]$. In the realistic model, however, fluctuations originating from the reservoir and quantum measurement substantially broaden this trajectory, resulting in the thickened distribution observed in both simulations and experiment.

The $\Delta E=280~\mu\mathrm{eV}$ case is instead much closer to the $\phi_r$-oscillating regime. Here, the circular trajectory predicted by the toy model, Supplementary Figure \ref{figS5}, evolves, in the full model, into a filled disk with maximum probability at its center. We attribute this behavior, again, to the combined effects of reservoir-induced fluctuations , which continuously modulates and broaden the radius of the ideal trajectory, transforming the thin circular orbit into a disk-like distribution. Furthermore, the phase-space distribution indicates that $\phi_r$ briefly enters the running regime in some smaller sub-intervals of the temporal domain (behavior confirmed by the numerical solution). This is reflected in the faint stripe extending over the remaining domain $[0,2\pi]$, corresponding to a much lower probability density. The theoretical distribution is slightly more localized than the experimental one, a discrepancy that can again be attributed to the idealized tight-binding model, which is less affected by noise than the experiment. Anyway, the interpretation we provided for the $\Delta E=280~\mu$eV regime accounts for the lower values spanned by $\Var(\phi_r)$, reflecting the stronger localization of the phase distribution. We can therefore conclude that, for $\Delta E=280~\mu\mathrm{eV}$, the system spends most of its time in the oscillating regime. This corresponds to Josephson oscillations characterized by a time-averaged population imbalance $\langle z\rangle$ closer to zero and a larger oscillation amplitude.

Finally, the phase-space distribution for the $ S$ regime suggests that the system reaches a stationary equilibrium in which both the relative phase and the relative amplitude remain nearly constant over time. This configuration can be understood as a regime where the combined effects of the reservoirs and condensation dynamics drive the system toward the ground state (the bonding state). Moreover, we note that if only the phase-space distribution at $0-$delay were considered, the $S$ case could easily be misidentified as a Josephson oscillation regime with the phase in the oscillating state. This further highlights the importance of introducing the delay-dependent analysis, which provides an unambiguous way to distinguish regimes exhibiting coherent Josephson oscillations from regimes in which no oscillations are present.

\section*{Supplementary Note 6: dissipative coupling $\gamma_H$ effect}\label{Sgammashift}
To emphasize the logic of the explanation, we focused on the first harmonic in antiphase. In this approximation, the minima and the maxima of $\rho(\tau)$ and $\Var(\phi_r)$ occur at $\tau=0$ and
$\tau=T/2$. The exact result, however, includes all harmonics and a general dissipative scenario. We verified numerically that the main deviation from our
approximations originates from the dissipative coupling $\gamma_H$ (linked to the
longer lifetime of the lower-energy eigenstate). It induces a small temporal shift between
the left and right intensities in the physical time domain: when one pillar reaches its
maximum intensity, the other one has not yet attained its minimum and reaches it only
after approximately $0.1$--$1.0$~ps (depending on the value of $\gamma_H$). In this case,
the total intensity is conserved only on average, not exactly at every instant. As a
result, the two signals, including their first harmonics, are not exactly in antiphase.
Following the arguments already developed, the consequences in the delay domain are
straightforward. The extrema of the $\tau$-oscillations are shifted by a small amount
$\epsilon(\gamma_H)$ toward larger delays, such that
$\tau_{\min}^{*}=\epsilon(\gamma_H)+nT$ and
$\tau_{\max}^{*}=T/2+\epsilon(\gamma_H)+nT, \ n\in \mathrm N$. The magnitude of the shift depends on the
value of $\gamma_H$.

This effect can also be observed experimentally in the $\Delta E=370~\mu\mathrm{eV}$
regime. By contrast, our analysis suggests that the value of $\gamma_H$ may be slightly
overestimated in the $\Delta E=280~\mu\mathrm{eV}$ case. Experimentally, the
corresponding shift is almost imperceptible, whereas the theoretical simulations predict
a somewhat more pronounced effect. Nevertheless, the chosen value of $\gamma_H$ provides
the best overall compromise between accurately reproducing the measurements and
maintaining a physically consistent parameter set across all three regimes.

\section*{Supplementary Note 7: Theoretical simulation of the temporal dynamics} \label{Stemporaldyn}
\begin{figure*}[h]
\centering
\includegraphics[width=0.6\textwidth]{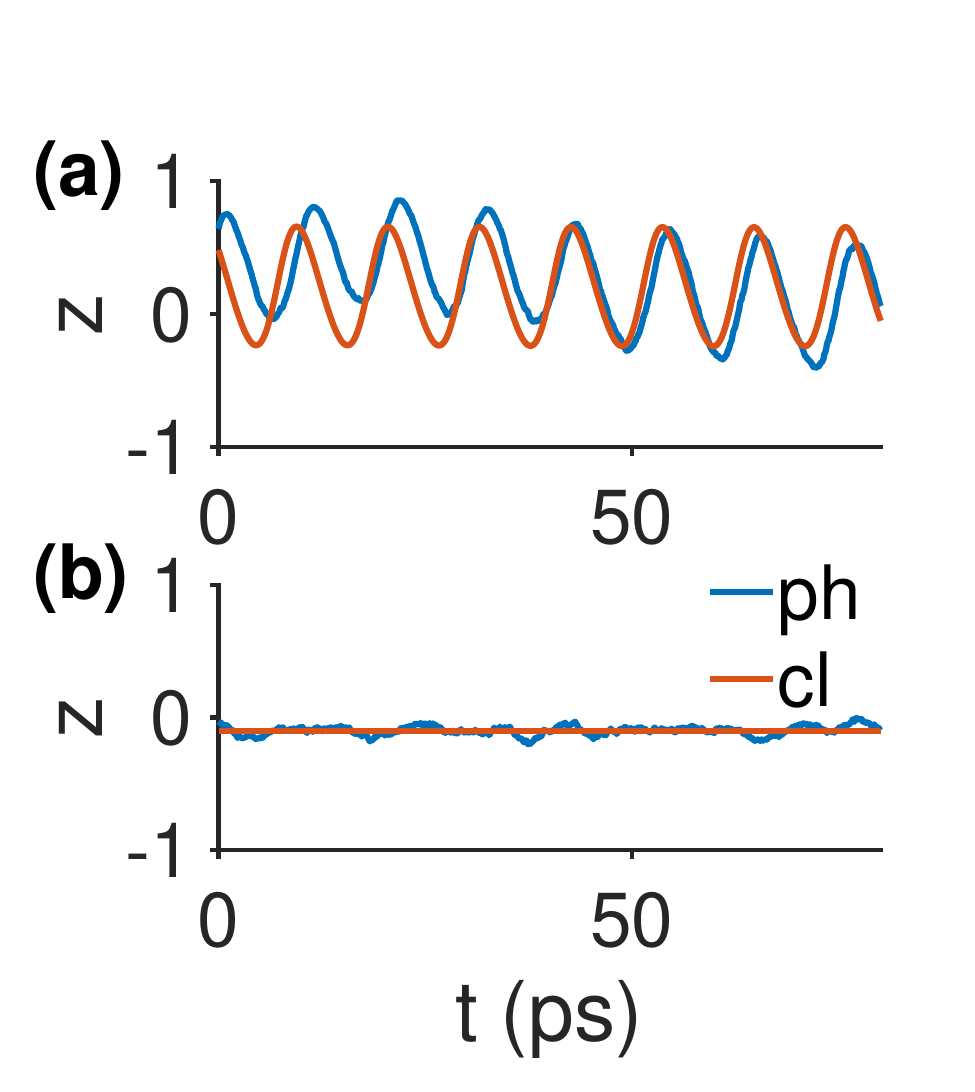}
\caption{Theoretical computation of the population imbalance $z(t)$ : (a) $\Delta E=370 \  \mu eV$; (b) $S$. The blue line is the 'physical' curve, obtained from the full theoretical model; the red curve is the 'clean' dynamics, obtained by neglecting the noisy terms in the same model.}\label{figS1}
\end{figure*}

The temporal dynamics is not directly accessible experimentally, but we can compute it theoretically. 
In Fig. \ref{figS1} we show the computed temporal dynamics of the population imbalance,
\begin{equation}
    z(t)=\frac{A_L(t)^2-A_R(t)^2}{A_L(t)^2+A_R(t)^2},
\end{equation}
for the two limit regimes: $\Delta E=370~\mu$eV and $ S$. 
The blue curve corresponds to the physical dynamics, obtained by solving the theoretical model shown in the main text. The red curve represents the noiseless dynamics, obtained by neglecting all stochastic contributions in the same model: $\eta(P)=0$ and $\zeta=[10^{-6},10^{-6}]$. The latter small perturbation is introduced only to initiate the evolution from the initial condition. Both curves are shown before applying the measurement simulation described in Supplementary Note 3, which is introduced only at a later stage for the statistical analysis. The time origin $t=0$ is defined as the first time step after the removal of the initial short transient (where the condensate is still forming).
For $\Delta E= 370~\mu$eV, the system exhibits a.c. Josephson oscillations, with the left pillar remaining, for most of the time, more populated than the right one, $\langle z \rangle_t>0$, due to the effect of the detuning $\delta$. In the opposite case, $ S,$  both $z(t)$ and $\phi_r(t)$ reach a stationary equilibrium constant value. Only fluctuations around these constants values are purely noisy.

\section*{Supplementary Note 8: Different statistics in the delay domain}
\begin{figure*}[h]
\centering
\includegraphics[width=0.7\textwidth]{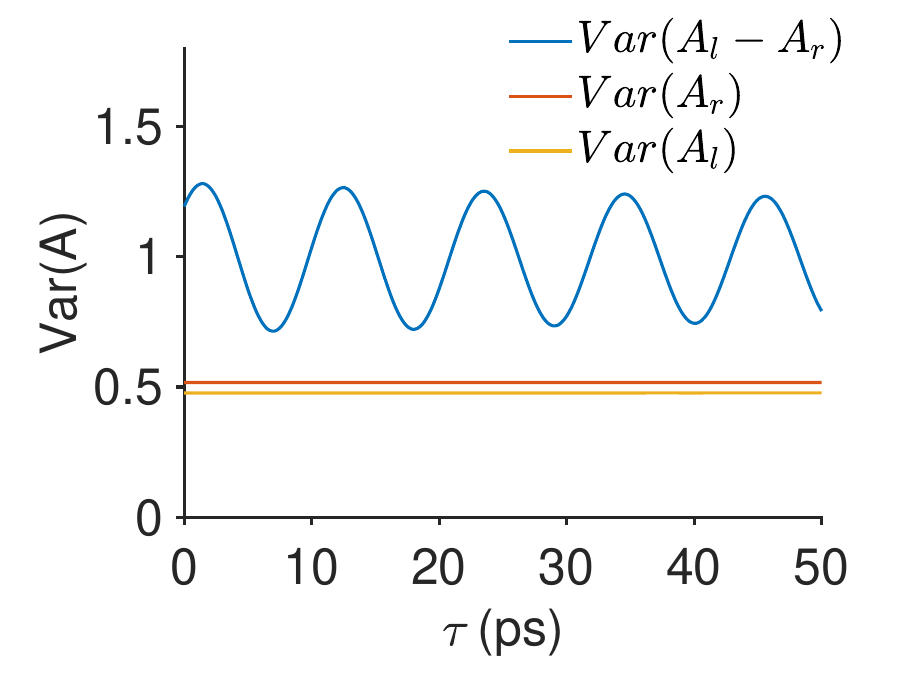}
\caption{$\Var(A_L(t+\tau))$ (yellow), $\Var(A_R(t+\tau))$ (orange), and $\Var(A_L(t+\tau)-A_R(t))$ (blue), obtained numerically from the full model of the main text in the regime $\Delta E=370~\mu$eV.}\label{figS8}
\end{figure*}

This delay-based statistical analysis applies only to relative observables, namely quantities comparing the left and right pillars. For a single pillar, introducing a delay merely shifts the measured field in time and therefore leaves any statistical quantity unchanged. For instance, although $A_L(t)$ may oscillate in time, its variance satisfies $\Var[A_L(t+\tau)] = \Var[A_L(t)]$, and therefore cannot exhibit $\tau$-dependent oscillations.
In contrast, relative observables are sensitive to the delay, leading to oscillations in their statistical properties. As an example, Fig.~\ref{figS8} shows the variances of the single amplitudes and of their relative difference as a function of the delay. The oscillation period is consistently set by the underlying period of the temporal dynamics. So, not only $\rho(\tau)$ and $\Var(\phi_r(\tau))$ exhibit $\tau$-oscillations, but other statistical quantities of relative observables can also be investigated and, when appropriately chosen, should exhibit the same characteristic period, as shown for $\Var(A_L(t+\tau)-A_R(t))$. The criteria determining such a choice, as well as whether more robust statistical quantities exist for this type of analysis, remain to be explored. 
\\
For instance, the expectation value of a linear relative quantity, such as
$$ \langle A_L(t+\tau)-A_R(t)\rangle
=\langle A_L(t+\tau)\rangle-\langle A_R(t)\rangle=const, $$
does not reveal any oscillations, as the expectation value is linear in its definition.
However, expectation values could provide a more direct route for connecting this delay-based statistical analysis to the underlying dynamics. Although they are not themselves measurable physical observables, they are more directly related to experimentally accessible observables than variances and correlations. For this reason, we aim to find a way to extend the delay-based statistical analysis to expectation values. A natural first step in this direction is to consider expectation values of nonlinear quantities, such as the amplitude imbalance,
\begin{equation}\label{ossnl}
\mathcal A(t,\tau)=\frac{A_L(t+\tau)-A_R(t)}
{A_L(t+\tau)+A_R(t)}.
\end{equation}
The nonlinearity of this observable should now counteract the oscillation-erasing effect associated with the linearity of the expectation value operator $\langle \cdot \rangle$. However, in our work, the expectation value of eq. \eqref{ossnl} over the full dataset does not exhibit clear $\tau$-oscillations, but remains almost constant. This may indicate that the nonlinearity of the observable is not sufficiently effective, leaving this aspect open for further investigation.
Therefore, to enhance the $\tau$-oscillations, we restrict the average to a selection window built around the maximum measured value of the left amplitude, $A_L^{*}=\max_{t_i} A_L(t_i)$. Specifically, we retain only data within a selection window   close to its maximum measured value, $A_L^*$=4, together with the corresponding measurements of the right amplitude. In other words, for each delay $\tau$, we keep only the measurements corresponding to the sampling times $t_i$ that satisfy

$$A_L^*-A_L(t_i+\tau)<\epsilon.$$

\begin{figure}[h]
\centering
\includegraphics[width=0.5\textwidth]{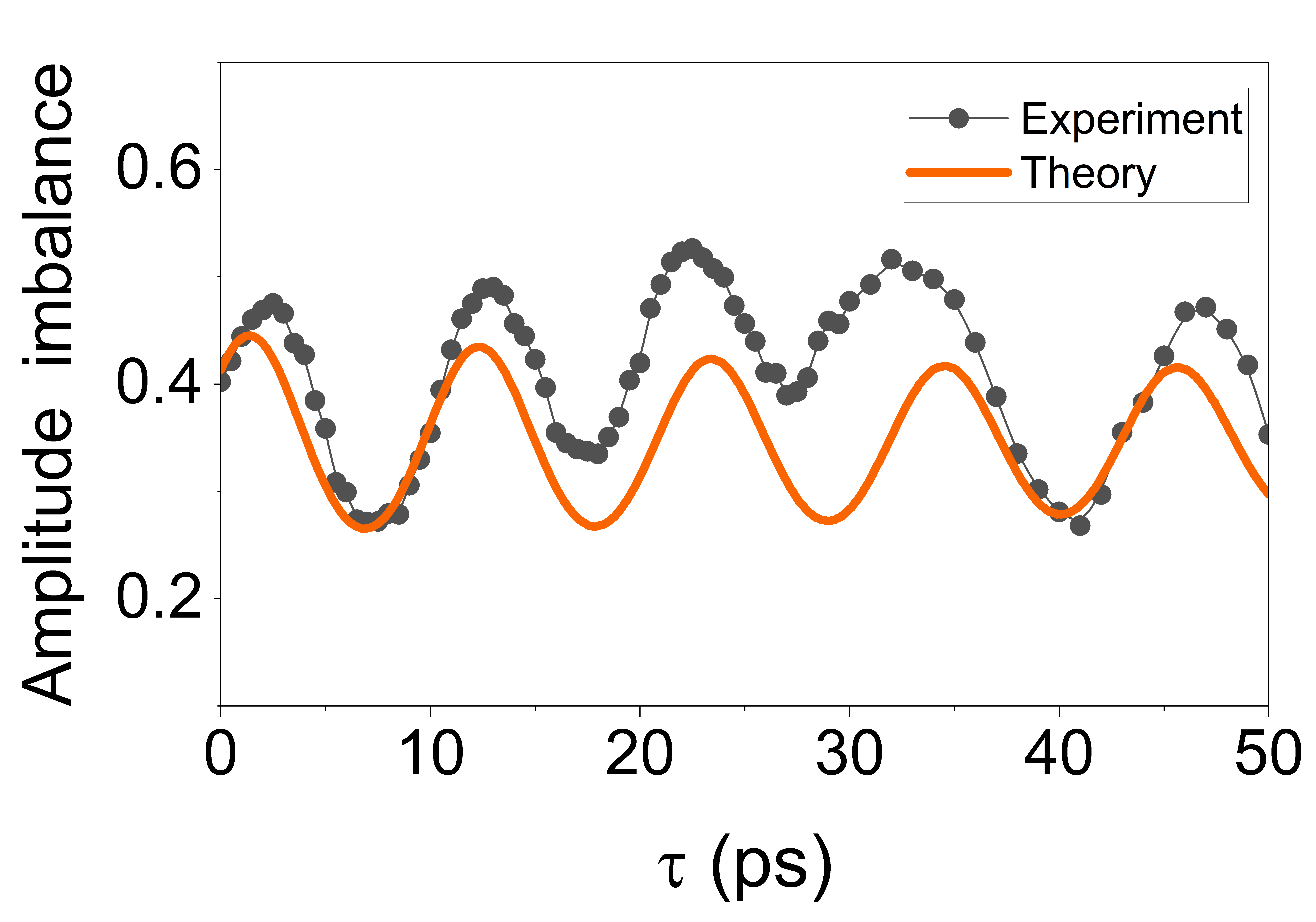}
\caption{\textbf{Amplitude imbalance for $370\, \mu \mathrm{eV}$.} Statistical average $\langle \mathrm{\left( A_{L}(t+\tau)-A_{R}(t)\right)/\left(A_{L}(t+\tau)+A_{R}(t)  \right)\rangle }$ (with selection window procedure), as a function of the relative time delay $\tau$. Both the experimental (black dots) and the theoretical (orange line) results are shown.}\label{fig5}
\end{figure}

 This procedure reveals clear $\tau$-oscillations, as shown in Fig.~\ref{fig5} for $\Delta E=370~\mu$eV. The resulting imbalance oscillates periodically with $\tau$, with a period consistent with the Josephson dynamics identified in our work and is closely reproduced by the numerical simulations. However, this quantity should be understood as a statistical average, $\langle\mathcal A(\tau)\rangle$ rather a direct observation of the temporal dynamics of the amplitude imbalance $\mathcal A(t,0)$. 

 This approach based on the selection window $\epsilon$ is applicable to any relative observable and should reveal $\tau$-oscillations even in linear ones. However, the amplitude of the $\tau$-oscillations depends on the value of $\epsilon$.  Nevertheless, it provides useful qualitative information on the otherwise inaccessible temporal dynamics and again, importantly, reliably identifies the oscillation period and the presence or absence of coherent oscillations.
